\documentclass[acmsmall]{acmart}
\acmJournal{TOPLAS}
\usepackage{array,tabularx,booktabs,subcaption,fancyvrb,placeins,needspace,pifont,afterpage}
\makeatletter
\def\@flsetnum#1{}
\let\weft@flcheckspace\@flcheckspace
\def\@flcheckspace#1#2{%
  \weft@flcheckspace#1#2%
  \ifdim#1<\ht\@currbox \@tempswafalse\fi}
\newcommand{\evaluationfloats}{%
  \setcounter{topnumber}{3}\setcounter{totalnumber}{3}}
\makeatother
\setcopyright{none}
\acmDOI{}\acmVolume{}\acmNumber{}\acmArticle{}\acmYear{}\acmMonth{0}
\newcommand{\weft}{\textsc{Weft}}
\newcommand{\weftlemmaname}{Lemma}
\newcommand{\weftpropositionname}{Proposition}
\newcommand{\wefttheoremname}{Theorem}
\newtheorem{weftlemma}{\weftlemmaname}[section]
\newtheorem{weftproposition}[weftlemma]{\weftpropositionname}
\newtheorem{wefttheorem}[weftlemma]{\wefttheoremname}

\definecolor{codeborder}{HTML}{88949C}
\definecolor{codeblue}{HTML}{315A77}
\definecolor{codeteal}{HTML}{171717}
\definecolor{codeamber}{HTML}{171717}

\newcommand{\code}[1]{\texttt{#1}}

\graphicspath{{figures/}}
\newcommand{\weftAffiliation}{Shandong University}
\newcommand{\weftCorrespondenceEmail}{dahogn@sdu.edu.cn}
\author{Zhenyu Zhang}
\author{Yanhu Wang}
\author{Shuhao Ren}
\author{Fan'an Meng}
\author{Hongjun Dai}
\email{\weftCorrespondenceEmail}
\affiliation{\institution{\weftAffiliation}\city{Jinan}\country{China}}
\renewcommand{\shortauthors}{Zhang et al.}
\hypersetup{keeppdfinfo=true}

\makeatletter
\newcommand{\weftByline}{%
  \vphantom{ANONYMOUS AUTHORS}%
  \smash{\raisebox{4pt}{\begin{tabular}[t]{@{}l@{}}
    {\fontsize{10pt}{12pt}\selectfont\def\and{, }\authors\textsuperscript{*}}\\[-5pt]
    {\footnotesize\normalfont\weftAffiliation\enspace\textbar\enspace
     \textsuperscript{*}Correspondence\enspace
     \href{mailto:\weftCorrespondenceEmail}{\weftCorrespondenceEmail}}
  \end{tabular}}}}
\patchcmd{\@mkauthors@i}
  {\addresses\@typeset@author@line}
  {\@author{\NoCaseChange{\weftByline}}\@typeset@author@line}
  {}{\PackageError{authors}{Cannot format the acmsmall author row}{}}
\makeatother

\authorsaddresses{}
\renewcommand{\footnotetextcopyrightpermission}[1]{}
\AtBeginDocument{%
\fancypagestyle{firstpagestyle}{%
  \fancyhf{}\fancyfoot[C]{\small\thepage}%
  }
\fancypagestyle{standardpagestyle}{%
  \fancyhf{}\fancyhead[LE,RO]{\small\thepage}%
  \fancyhead[LO]{\small\shorttitle}\fancyhead[RE]{\small\shortauthors}%
  }
\pagestyle{standardpagestyle}}

\newcommand{\WMAttentionReferenceGainMax}{1.48}
\newcommand{\WMAttentionReferenceGainMin}{1.31}
\newcommand{\WMAttentionStateGainMax}{5.09}
\newcommand{\WMAttentionStateGainMin}{3.33}
\newcommand{\WMChargedSLOC}{13,265}
\newcommand{\WMEncodings}{57}
\newcommand{\WMEncodingsAcrossFamilies}{31}
\newcommand{\WMHelperDefinitions}{156}

\newcommand{\WMHelpersAcrossTargets}{53}
\newcommand{\WMIQCompilerAdded}{105}
\newcommand{\WMIQCompilerRemoved}{23}

\newcommand{\WMIQNewSLOC}{60}
\newcommand{\WMIQSecondSLOC}{24}
\newcommand{\WMIQSharedSLOC}{28}
\newcommand{\WMKOneLocalQFour}{1.13}
\newcommand{\WMKOneSharedQSix}{1.08}

\newcommand{\WMMXNewSLOC}{68}
\newcommand{\WMMXSecondSLOC}{49}

\newcommand{\WMNVCompilerAdded}{9}

\newcommand{\WMNVNewSLOC}{79}
\newcommand{\WMNVSecondSLOC}{57}

\newcommand{\WMPrograms}{250}

\newcommand{\WMQFourWeftGroupCostMax}{1.00}
\newcommand{\WMQFourWeftGroupCostMin}{0.99}

\newcommand{\WMQSixWeftGroupCostMax}{1.01}
\newcommand{\WMQSixWeftGroupCostMin}{1.00}

\newcommand{\WMRVVCaseNames}{140}
\newcommand{\WMRVVOneProgram}{93}
\newcommand{\WMReuseFactor}{2.50}

\newcommand{\WMSGGroupingMax}{1.04}
\newcommand{\WMSGGroupingMin}{0.96}
\newcommand{\WMSGSharingMax}{1.25}
\newcommand{\WMSGSharingMin}{1.10}

\newcommand{\WMSharedHelpers}{101}

\newcommand{\WMSourceRowsEN}{Dot kernels & 80 & 0.529 & 0.673 & 68/80\\
Row quantization & 6 & 0.643 & 0.732 & 6/6\\
Row dequantization & 46 & 0.739 & 0.952 & 23/46\\}

\newcommand{\WMStateRowsEN}{Welford & $1\!\times\!4096$ & 1/256 & 19.6 & 0.400 & 0.478 & 48.96\\
Welford & $128\!\times\!4096$ & 1/256 & 2,530 & 51.3 & 66.1 & 49.27\\
Welford & $256\!\times\!16384$ & 1/256 & 20,100 & 610.8 & 663.7 & 32.85\\
Attention & $1\!\times\!512$ & 1/16 & 13.4 & 4.01 & 5.81 & 3.33\\
Attention & $32\!\times\!512$ & 4/16 & 604.0 & 124.4 & 184.6 & 4.85\\
Attention & $128\!\times\!1024$ & 4/16 & 3,470 & 680.8 & 892.9 & 5.09\\}

\newcommand{\WMUniqueSLOC}{5,296}
\newcommand{\WMWelfordReferenceGainMax}{1.29}
\newcommand{\WMWelfordReferenceGainMin}{1.09}
\newcommand{\WMWelfordStateGainMax}{49.27}
\newcommand{\WMWelfordStateGainMin}{32.85}

\newcommand{\RangeQFourSG}{7.68}
\newcommand{\RangeQSixSG}{20.38}
\newcommand{\RangeQFourKOne}{6.23}
\newcommand{\RangeQSixKOne}{10.92}
\newcommand{\EncodedQFour}{8.06}
\newcommand{\PacketsQFour}{1.90}
\newcommand{\EncodedQSix}{7.12}
\newcommand{\PacketsQSix}{1.60}
\newcommand{\EncodedScalarLoadsAfter}{2}
\newcommand{\EncodedScalarLoadsBefore}{98}
\newcommand{\IntegerQFive}{1.69}
\newcommand{\IntegerQSix}{1.78}
\newcommand{\PackedQThree}{1.21}
\newcommand{\ForwardRMS}{1.20}
\newcommand{\ForwardLN}{1.93}
\newcommand{\FragmentAffine}{2.03}
\newcommand{\FragmentAffineDecode}{1.93}
\newcommand{\FragmentCenteredDecode}{1.90}
\newcommand{\LayoutAffine}{1.36}
\newcommand{\FrontendSLOC}{5,158}
\newcommand{\CanonicalSLOC}{4,996}
\newcommand{\RuntimeSLOC}{4,598}
\newcommand{\XEightSixSLOC}{13,744}
\newcommand{\RISCVSLOC}{94,636}
\newcommand{\IntegrationSLOC}{1,910}

\newcommand{\UpstreamFiles}{21}
\newcommand{\UpstreamAdded}{765}
\newcommand{\UpstreamRemoved}{167}
\newcommand{\RuntimeGGMLAdaptedSLOC}{25}
\newcommand{\RuntimeWeftAdapterSLOC}{159}
\newcommand{\RuntimeExecutorSLOC}{184}
\newcommand{\TuningCandidates}{3}
\newcommand{\TuningSeconds}{1.52}

\newcommand{\DevelopmentFeedbackRows}{%
GEMM & 2.01 & 2.04 & 2.373 & 1878.0 \\
Q4\_K projection & 4.35 & 4.38 & 0.328 & 204.0 \\
Online attention & 5.35 & 5.38 & 0.162 & 66.7 \\
Welford & 1.31 & 1.52 & 0.260 & 168.3 \\
}

\providecommand{\ThreadGemmScaling}{5.15}

\providecommand{\ThreadGemmEightRatio}{1.26}
\providecommand{\ThreadProjectionScaling}{5.74}

\providecommand{\ThreadProjectionEightRatio}{1.93}
\providecommand{\ThreadWelfordScaling}{10.46}

\providecommand{\ThreadWelfordEightRatio}{1.13}

\providecommand{\QFourBoundaryNativeMs}{1.607}
\providecommand{\QFourBoundaryPreparedMs}{0.870}
\providecommand{\QFourBoundaryComputeMs}{0.786}
\providecommand{\QFourBoundaryGridMs}{0.777}
\providecommand{\QFourBoundaryFullPrefillSpeed}{2.05}

\providecommand{\RMSXDoubleSpeed}{1.31}
\providecommand{\RMSXFloatSpeed}{1.86}
\providecommand{\RMSXChoiceGain}{1.42}
\providecommand{\RMSKThreeDoubleSpeed}{2.56}
\providecommand{\RMSKThreeFloatSpeed}{3.68}
\providecommand{\RMSKThreeChoiceGain}{1.44}
\providecommand{\RMSPrecisionRows}{%
x86 & $128\times 4096$ & 385.9 & 293.8 & 207.3 & 1.31$\times$ & 1.42$\times$ \\
K3 & $128\times 4096$ & 3283.2 & 1283.8 & 893.2 & 2.56$\times$ & 1.44$\times$ \\
}

\providecommand{\IntegratedQFourDecodeMin}{1.00}
\providecommand{\IntegratedQFourDecodeMax}{1.19}

\providecommand{\SourceRangeGainMin}{1.19}
\providecommand{\SourceRangeGainMax}{1.24}

\providecommand{\ConstructSGDecode}{1.43}
\providecommand{\ConstructSGThreshold}{4}
\providecommand{\ConstructSGPrefill}{1.18}
\providecommand{\ConstructKOneDecode}{6.04}
\providecommand{\ConstructKOneThreshold}{9}
\providecommand{\ConstructKOnePrefill}{1.15}
\providecommand{\ConstructionRowsEN}{%
SG2044 & 1 & 11.69 & 8.19 & 8.17 & Wide dot\\
SG2044 & 128 & 657.54 & 767.53 & 650.90 & Fields\\
K1 & 1 & 99.32 & 16.44 & 16.44 & Wide dot\\
K1 & 128 & 1420.87 & 1639.29 & 1428.86 & Fields\\%
}

\renewcommand{\WMQFourWeftGroupCostMin}{0.99}
\renewcommand{\WMQFourWeftGroupCostMax}{1.00}
\renewcommand{\WMQSixWeftGroupCostMin}{0.99}
\renewcommand{\WMQSixWeftGroupCostMax}{1.01}

\providecommand{\AuthorBlockGainMin}{2.24}
\providecommand{\AuthorBlockGainMax}{3.62}

\providecommand{\AuthorSingleGainMin}{1.92}
\providecommand{\AuthorSingleGainMax}{2.16}
\providecommand{\AuthorMultiUpdateMin}{1.52}
\providecommand{\AuthorMultiUpdateMax}{2.10}
\providecommand{\AuthorQSixDeferredBlock}{2.53}

\providecommand{\DeferredQFourMany}{1.09}
\providecommand{\DeferredQSixOne}{1.42}
\providecommand{\DeferredRows}{%
Q4\_K & 1 & 1/1 & 0.084 & 0.064 & 1.32$\times$\\
Q4\_K & 16 & 1/4 & 0.861 & 0.787 & 1.09$\times$\\
Q6\_K & 1 & 1/1 & 0.148 & 0.104 & 1.42$\times$\\
Q6\_K & 16 & 4/8 & 0.845 & 0.846 & 1.00$\times$\\%
}

\providecommand{\VEighteenCMin}{}
\renewcommand{\VEighteenCMin}{1.12}
\providecommand{\VEighteenCMax}{}
\renewcommand{\VEighteenCMax}{2.55}
\providecommand{\VEighteenExoMin}{}
\renewcommand{\VEighteenExoMin}{1.74}
\providecommand{\VEighteenExoMax}{}
\renewcommand{\VEighteenExoMax}{2.66}
\providecommand{\VEighteenTensorIRMin}{}
\renewcommand{\VEighteenTensorIRMin}{2.54}
\providecommand{\VEighteenTensorIRMax}{}
\renewcommand{\VEighteenTensorIRMax}{5.24}
\providecommand{\VEighteenTritonMin}{}
\renewcommand{\VEighteenTritonMin}{2.65}
\providecommand{\VEighteenTritonMax}{}
\renewcommand{\VEighteenTritonMax}{9.24}
\providecommand{\WMQFourWeftGroupCostMin}{}
\renewcommand{\WMQFourWeftGroupCostMin}{0.99}
\providecommand{\WMQFourWeftGroupCostMax}{}
\renewcommand{\WMQFourWeftGroupCostMax}{1.01}
\providecommand{\AuthorQFourRetained}{}
\renewcommand{\AuthorQFourRetained}{2.04}

\providecommand{\SharedQFourBefore}{}
\renewcommand{\SharedQFourBefore}{0.334}
\providecommand{\SharedQFourAfter}{}
\renewcommand{\SharedQFourAfter}{0.082}

\providecommand{\WMQSixWeftGroupCostMin}{}
\renewcommand{\WMQSixWeftGroupCostMin}{0.99}
\providecommand{\WMQSixWeftGroupCostMax}{}
\renewcommand{\WMQSixWeftGroupCostMax}{1.00}
\providecommand{\AuthorQSixRetained}{}
\renewcommand{\AuthorQSixRetained}{1.97}

\providecommand{\SharedQSixBefore}{}
\renewcommand{\SharedQSixBefore}{0.454}
\providecommand{\SharedQSixAfter}{}
\renewcommand{\SharedQSixAfter}{0.076}

\providecommand{\AuthorBlockGainMin}{}
\renewcommand{\AuthorBlockGainMin}{2.34}
\providecommand{\AuthorBlockGainMax}{}
\renewcommand{\AuthorBlockGainMax}{3.70}

\providecommand{\AuthorSingleGainMin}{}
\renewcommand{\AuthorSingleGainMin}{1.67}
\providecommand{\AuthorSingleGainMax}{}
\renewcommand{\AuthorSingleGainMax}{1.95}
\providecommand{\AuthorMultiUpdateMin}{}
\renewcommand{\AuthorMultiUpdateMin}{1.53}
\providecommand{\AuthorMultiUpdateMax}{}
\renewcommand{\AuthorMultiUpdateMax}{2.39}
\providecommand{\AuthorQSixDeferredBlock}{}
\renewcommand{\AuthorQSixDeferredBlock}{3.10}
\providecommand{\VEighteenQFourSharing}{}
\renewcommand{\VEighteenQFourSharing}{1.30}
\providecommand{\VEighteenAppDecodeComputeMin}{}
\renewcommand{\VEighteenAppDecodeComputeMin}{1.15}
\providecommand{\VEighteenAppDecodeComputeMax}{}
\renewcommand{\VEighteenAppDecodeComputeMax}{1.22}
\providecommand{\VEighteenAppDecodeQuantizerMin}{}
\renewcommand{\VEighteenAppDecodeQuantizerMin}{1.00}
\providecommand{\VEighteenAppDecodeQuantizerMax}{}
\renewcommand{\VEighteenAppDecodeQuantizerMax}{1.03}
\providecommand{\VEighteenAppDecodeFullMin}{}
\renewcommand{\VEighteenAppDecodeFullMin}{1.18}
\providecommand{\VEighteenAppDecodeFullMax}{}
\renewcommand{\VEighteenAppDecodeFullMax}{1.22}

\providecommand{\VEighteenDecodeCoverageMin}{}
\renewcommand{\VEighteenDecodeCoverageMin}{74.52}
\providecommand{\VEighteenDecodeCoverageMax}{}
\renewcommand{\VEighteenDecodeCoverageMax}{90.56}

\providecommand{\VEighteenAppRoleRows}{%
Llama 2 & Decode & 1.22$\times$ & 1.00$\times$ & 1.22$\times$\\
DeepSeek & Decode & 1.16$\times$ & 1.03$\times$ & 1.19$\times$\\
Qwen 2.5 & Decode & 1.15$\times$ & 1.02$\times$ & 1.18$\times$\\
Llama 2 & Prefill & 1.58$\times$ & 1.01$\times$ & 1.70$\times$\\
DeepSeek & Prefill & 1.18$\times$ & 1.06$\times$ & 1.19$\times$\\
Qwen 2.5 & Prefill & 1.10$\times$ & 1.03$\times$ & 1.15$\times$\\%
}

\providecommand{\VNFormatTokens}{70}
\providecommand{\VNInitialTokens}{1142}
\providecommand{\VNFormatSavingsMin}{75}
\providecommand{\VNFormatSavingsMax}{86}
\providecommand{\VNIncrementRows}{%
\weft{} & 1,142 & 1 & +70/$-$0\\
Intrinsic C & 1,661 & 2 & +283/$-$0\\
Exo 2 & 3,421 & 3 & +477/$-$9\\
TensorIR & 3,030 & 2 & +366/$-$2\\
Triton CPU & 1,624 & 2 & +379/$-$12\\%
}
\providecommand{\VNBindingRows}{%
Q4\_K & 1 & 256/1$\times$1$^{R}$ & 512/1$\times$8$^{R}$ & 512/1$\times$1$^{R}$ & 4 & 1$\times$4$^{R}$\\
Q4\_K & 16 & 256/4$\times$1 & 512/4$\times$4 & 256/4$\times$8 & 4 & 4$\times$4\\
Q4\_K & 128 & 256/4$\times$1 & 512/1$\times$4 & 256/4$\times$8 & 4 & 1$\times$8\\
Q6\_K & 1 & 128/1$\times$1$^{R}$ & 256/1$\times$4 & 512/1$\times$4$^{R}$ & 4 & 1$\times$8$^{R}$\\
Q6\_K & 16 & 256/1$\times$1 & 256/4$\times$4 & 512/1$\times$4 & 8 & 4$\times$8\\
Q6\_K & 128 & 256/1$\times$1 & 256/4$\times$4 & 512/4$\times$4 & 8 & 1$\times$4\\%
}

\newcommand{\VNFamilyRowsEN}{%
Quantized dot & 192 & 155 & 1.33$\times$ \\
Complete projection & 200 & 175 & 1.54$\times$ \\
Format conversion & 108 & 105 & 2.11$\times$ \\
Dense / matrix tiles & 19 & 17 & 1.28$\times$ \\
Elementwise / row & 24 & 24 & 1.82$\times$ \\
}

\providecommand{\OverallMatched}{543}
\providecommand{\OverallFaster}{476}

\providecommand{\OverallMaximum}{22.35}
\providecommand{\OverallModelCount}{8}

\providecommand{\OverallGMSg}{1.60}
\providecommand{\OverallGMKOne}{1.54}
\providecommand{\OverallGMKThree}{1.83}
\providecommand{\OverallGMX}{1.32}
\providecommand{\OverallXSoftmax}{4.68}
\providecommand{\OverallXRms}{1.85}

\providecommand{\OverallXNvDecode}{1.02}
\providecommand{\OverallGMMin}{1.32}
\providecommand{\OverallGMMax}{1.83}
\providecommand{\OverallProjectionMin}{0.970}
\providecommand{\OverallProjectionMax}{2.33}
\providecommand{\OverallNvRvvMin}{4.62}
\providecommand{\OverallNvRvvMax}{9.53}
\providecommand{\OverallXHardwareMin}{0.950}
\providecommand{\OverallXHardwareMax}{1.87}
\providecommand{\OverallKOneHardwareMin}{0.960}
\providecommand{\OverallKOneHardwareMax}{1.13}
\providecommand{\OverallKThreeHardwareMin}{1.01}
\providecommand{\OverallKThreeHardwareMax}{1.27}
\providecommand{\OverallFpGgmlMin}{1.61}
\providecommand{\OverallFpGgmlMax}{1.75}
\providecommand{\OverallFpOpenblasMin}{1.06}
\providecommand{\OverallFpOpenblasMax}{1.21}
\providecommand{\OverallFpOnednnMin}{0.982}
\providecommand{\OverallFpOnednnMax}{1.03}

\providecommand{\OverallAppPrefillGM}{1.27}
\providecommand{\OverallAppPrefillMax}{1.70}
\providecommand{\OverallAppXPrefillMin}{1.15}
\providecommand{\OverallAppXPrefillMax}{1.70}
\providecommand{\OverallAppSgPrefillMin}{1.17}
\providecommand{\OverallAppSgPrefillMax}{1.26}
\providecommand{\OverallAppKOnePrefillMin}{1.19}
\providecommand{\OverallAppKOnePrefillMax}{1.43}
\providecommand{\OverallAppKThreePrefillMin}{1.16}

\providecommand{\OverallAppDecodeGM}{1.14}
\providecommand{\OverallAppDecodeMax}{1.36}
\providecommand{\OverallAppXDecodeMin}{1.18}
\providecommand{\OverallAppXDecodeMax}{1.22}
\providecommand{\OverallAppSgDecodeMin}{1.01}
\providecommand{\OverallAppSgDecodeMax}{1.02}
\providecommand{\OverallAppKOneDecodeMin}{1.03}
\providecommand{\OverallAppKOneDecodeMax}{1.17}
\providecommand{\OverallAppKThreeDecodeMin}{1.36}

\title{Weft: A Composable Programming Model and Compiler for High-Performance CPU Kernels}
\renewcommand{\shorttitle}{Weft: CPU Kernel Programming and Compilation}
\begin{document}
\begin{abstract}
CPUs are becoming AI processors: x86, Arm and RISC-V have all added vector and matrix extensions for neural inference. The kernels in between lag behind, because CPU kernels are hard to write: one piece of code settles both how a numerical method organizes its work and how that work fits one instruction set, so each new weight format or processor calls for new kernels. GPUs met the same problem with a programming abstraction: in block-level languages such as Triton, authors write block programs and a compiler maps them onto threads and memory. CPUs lack an abstraction for what makes their kernels fast. A CPU kernel's speed starts with its organization: what its stored bits mean, how arithmetic forms its intermediate results, which computations share prepared data, and how long state persists. Existing languages express this organization, but compose its decisions through block sizes, schedules, buffers or instructions that also fix its physical realization. We present \weft{}, a programming model and compiler that make a kernel's organization programmable. A \weft{} program, written in an extension of Triton, states each decision at its own logical scope; a scope fixes what each computation observes, never where a value resides. The compiler uses the same definitions to choose storage, layouts and vector or matrix instructions on x86 and RISC-V, and we prove that its partitioning of logical values and state across physical storage preserves permitted numerical results and observable effects. Across \OverallMatched{} matched operator--platform comparisons on four CPUs, generated kernels achieve per-target geometric-mean speedups of \OverallGMMin{}--\OverallGMMax{}$\times$ over production libraries; in \OverallModelCount{} llama.cpp deployments, prompt processing and token generation speed up by geometric means of \OverallAppPrefillGM{}$\times$ and \OverallAppDecodeGM{}$\times$. Adding a second weight format to a complete kernel takes \VNFormatTokens{} source tokens, \VNFormatSavingsMin{}--\VNFormatSavingsMax{}\% fewer than in four other approaches.
\end{abstract}
\maketitle
\suppressfloats[t]
\section{Introduction}
\label{sec:intro}
CPUs are turning into AI processors. x86, Arm and RISC-V have each added matrix and wide-vector extensions built for neural workloads, and vendors now ship ``AI CPUs'' whose cores run language models directly; on laptops, phones and embedded boards, engines such as llama.cpp already do~\cite{ggml2026llamacpp,tmac2025}. Numerical methods move just as fast: lookup-based and low-bit multiplication, fused attention and state-space algorithms each trade precision, memory traffic and arithmetic cost differently~\cite{lutgemm2024,tmac2025,dao2022flashattention,dao2024mamba2}, and the widely used C/C++ engine llama.cpp keeps adding weight formats and fused operators~\cite{ggml2026llamacpp}. Every such method has to become a kernel on every such processor, and that kernel is still written by hand.

\begin{figure}[!t]
\centering\includegraphics[width=\linewidth]{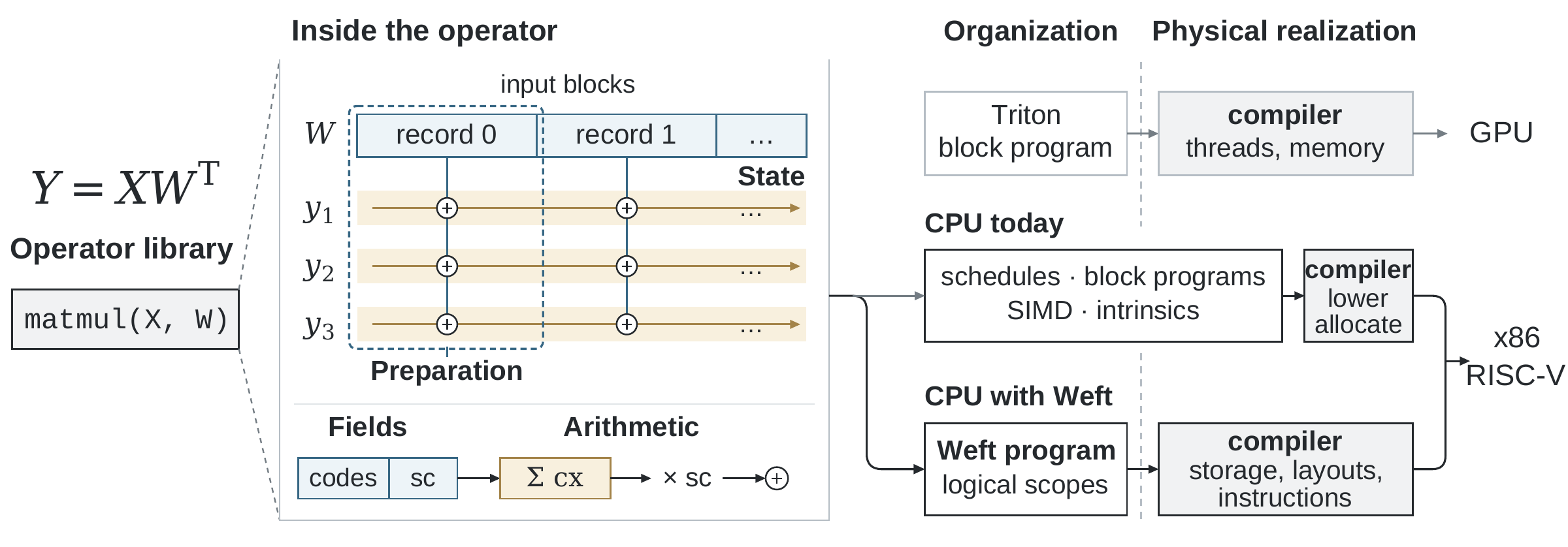}
\caption{The missing abstraction in CPU kernel development. A projection's fields, partials, shared preparation and accumulator occupy different scopes inside one operator (left and middle). GPU block programs delegate their physical realization to a compiler. Existing CPU approaches couple organization to schedules, buffers or instructions; \weft{} states the four decisions in independently scoped definitions and its compiler constructs storage, layouts and instructions for each target. Blue marks weight fields; ochre marks partials and state.}
\label{fig:overview}
\Description{An operator interface opens onto the decisions inside a quantized projection: stored fields, partials, shared preparation and accumulators. Three rows compare what authors write and what compilers construct for GPU block programs, current CPU code and Weft programs compiled for x86 and RISC-V.}
\end{figure}

\begingroup\looseness=-1
CPU kernels are hard to write because one piece of code answers two questions. The first is how the method organizes its work. A quantized linear layer stores weights as packed integer codes with per-group scales, yet its interface specifies only $Y=XW^\top$. A fast kernel decides what the packed bits mean (\emph{field interpretation}), sums a few integer products into a narrow partial before applying each group's scale (\emph{arithmetic form}), decodes weights once for several outputs (\emph{preparation scope}) and keeps accumulators alive across the whole reduction (\emph{state lifetime})~\cite{ladder2024,qfactory2025,tmac2025}; these decisions form the kernel's \emph{organization}. The second is how that work fits one machine---its \emph{physical realization}: which registers hold decoded weights, which instructions form the partials and what passes through a buffer. With intrinsics, both answers are the same lines of code: changing one decision touches many lines, and each new format or processor starts over. GGML, llama.cpp's tensor library, keeps a separate kernel for each format, instruction set and RISC-V vector length; NVFP4, a four-bit floating-point format, lacks one in our RISC-V builds and falls back to generic C~\cite{ggml2026llamacpp}.
\par\endgroup

GPUs met the same problem with a programming abstraction: in Triton and later block- and tile-level languages, an author writes a program over tensor blocks and a compiler maps each block onto the machine~\cite{tillet2019triton,hidet2023,wang2026tilelang,tilus2026,spector2025thunderkittens}. Triton is already used to write many GPU kernels; extending it to CPUs would keep authors in one language and toolchain. On a CPU, however, a block's extents serve three purposes that need different values: how many outputs share a decoded input, how much state is carried, and how much data the backend must fit in registers. Scheduling languages separate a computation from its schedule, but the schedule expresses sharing and state through loop and buffer placement for a target~\cite{ragankelley2013halide,feng2023tensorir,ikarashi2025exo2}. In both, organization is expressed through the blocks or schedules that realize it, without an independently scoped form for each decision (Section~\ref{sec:background-approaches}). CPU kernels lack a programming abstraction for their organization.

Our observation is that these mechanisms say more than their authors mean. Buffers, loop placement and block sizes combine an intended computation with an arrangement for producing and holding its values. Yet the intention is which computations observe which values: these rows see the same decoded weights, this update sees the result of the last. Organization can state those observations without fixing where values reside. The four decisions then name no physical storage, so an author can change one while the others keep their meaning. The same statements give a compiler the facts it needs, such as how long a value must live and when a wide instruction computes the same narrow result (Section~\ref{sec:background-observation}).

We present \weft{}, a programming model and compiler for CPU kernels built on this observation (Figure~\ref{fig:overview}).\footnote{The Triton--Weft implementation for RISC-V and x86 is available at \url{https://github.com/Tianchen-ai/triton-weft}, with build instructions and runnable kernel examples.} \weft{} extends Triton's division of work from blocks to organization, with a construct for each decision: an Encoding for field interpretation, typed groups for arithmetic form, a stage for preparation scope and a state for state lifetime. It reuses Triton's tensor operations, helpers and just-in-time (JIT) compilation. Levels give these definitions named logical scopes, never registers or hardware tiles. Leaving physical storage to the compiler raises two problems. The language must define what every consumer observes under any composition of these definitions, which \weft{}'s typing, scope and effect rules do (Section~\ref{sec:model}). The compiler must fit logical values that exceed a core's registers and choose among realizations that compute the same result at different cost; it partitions shared fields and state under a preservation theorem and selects a realization for each x86 and RISC-V target (Section~\ref{sec:compiler}).

Across \OverallMatched{} matched operator--platform comparisons on four CPUs, generated kernels are faster than production libraries in \OverallFaster{}, with per-target geometric-mean speedups of \OverallGMMin{}--\OverallGMMax{}$\times$. Across \OverallModelCount{} model--platform deployments of llama.cpp, prompt processing (prefill) and token generation (decode) achieve geometric-mean speedups of \OverallAppPrefillGM{}$\times$ and \OverallAppDecodeGM{}$\times$, with maxima of \OverallAppPrefillMax{}$\times$ and \OverallAppDecodeMax{}$\times$. On the same projections written in intrinsic C, Exo~2 and TensorIR, \weft{} is \VEighteenCMin{}--\VEighteenTensorIRMax{}$\times$ faster, and adding a second weight format takes \VNFormatTokens{} source tokens, \VNFormatSavingsMin{}--\VNFormatSavingsMax{}\% fewer than in four other approaches.

\Needspace{5\baselineskip}
\noindent Our contributions are:
\begin{itemize}
\item A programming model that makes a CPU kernel's organization programmable. Field interpretation, arithmetic form, preparation scope and state lifetime become source definitions at independent logical scopes, and typing, scope and effect rules give every composition a definite meaning.
\item A compilation method that builds efficient physical realizations from these definitions. Scope-preserving partitioning splits shared fields and state across physical storage under a partition-preservation theorem, and field positions in records, value ranges and state uses drive the selection of a realization for each target.
\item A Triton-based system and its evaluation. Generated kernels outperform production libraries on four CPUs and inside llama.cpp, changing one source decision changes the work a kernel performs, stateful algorithms compose under the same rules, and new formats and operators reuse existing definitions and compiler mechanisms across targets.
\end{itemize}

\section{Background and Motivation}
\label{sec:background}
\subsection{Organization Determines the Work}
\label{sec:background-work}
A kernel's formula leaves room to change the work it performs. Quantized multiplication can sum integer products before applying a scale, avoiding a floating-point operation on every weight. Online attention updates a running summary instead of storing all scores, and state-space and linear-attention algorithms carry state from one input to the next~\cite{qfactory2025,dao2022flashattention,dao2024flashattention2,dao2024mamba2,katharopoulos2020linear}. Each method decides what its stored bits mean and which intermediate values to form, share and retain. These decisions are the kernel's organization (Section~\ref{sec:intro}); they set its cost on the processor.

Q4\_K, a 4-bit weight format of GGML~\cite{ggml2026llamacpp}, shows these decisions at work. Each record stores 256 weights as integer codes $q_i$. Every \emph{coefficient group} $g$ of $G=32$ codes shares a scale $a_g=d\,\mathrm{sc}_g$ and an offset $b_g=d_{\min}m_g$, where $\mathrm{sc}_g$ and $m_g$ are stored integers and $d$ and $d_{\min}$ are floating-point factors shared by the record. A kernel can reconstruct every weight $a_gq_i-b_g$ before multiplication, or it can sum products first. For activation values $x_i$, the two forms satisfy, ignoring rounding,
\begin{equation}
\sum_{i\in g}(a_gq_i-b_g)x_i
=a_g\underbrace{\sum_{i\in g}q_ix_i}_{S_g}
-b_g\underbrace{\sum_{i\in g}x_i}_{B_g}.
\label{eq:group}
\end{equation}
Over a reduction of length $K$, the right side applies the scale and offset $K/G$ times instead of $K$, because the coefficients move outside the sums. The term $B_g$ depends only on activations, so it can serve every output using those activations; GGML pairs Q4\_K weights with Q8\_K activations, which hold 256 eight-bit values, a scale and small-group sums used to form $B_g$.

Our running program forms four-product partials, matching x86's Vector Neural Network Instructions (VNNI): each dot-product lane sums four unsigned-by-signed byte products into 32 bits. The program declares a 16-bit partial, which these products always fit because each combines an unsigned 4-bit code with a signed 8-bit activation. It widens these partials, weights them by $\mathrm{sc}_g$ and reduces the record to a 32-bit integer before applying $d$ and the activation scale; the offset term similarly combines $m_g$ with activation sums before scaling.

This kernel makes four decisions, each at its own scope. Field interpretation gives every 32 codes a coefficient pair. Arithmetic form sums four products in a 16-bit partial and applies each scale to a group of partials. Preparation scope decides which output rows read the same decoded fields. State lifetime keeps a floating-point accumulator across the input blocks of the reduction. The decisions still interact: a wider preparation scope opens more reuse of one decoding and competes with the rows' accumulators for registers, and a different arithmetic form changes which coefficient meets which partial and when the result enters the accumulator. Their best settings depend on shape and target (Section~\ref{sec:eval-model}).

\subsection{Where Organization Lives Today}
\label{sec:background-approaches}
A programming approach determines which objects an author composes and who maps them to an instruction-set architecture (ISA). Table~\ref{tab:interfaces} asks one question of each approach: where does an author state each of the four decisions? One change to the running kernel makes the comparison concrete: compute each four-product partial at 16 bits (arithmetic form), share decoded fields among a group of output rows (preparation scope) and carry the output accumulators across input blocks (state lifetime).

\begin{table}[!t]
\caption{Where authors state the four decisions, which definitions they reuse, and who supplies the physical realization. $\bullet$: typed logical or source-domain construct, such as a Halide cast or a \weft{} typed group. $\lozenge$: scheduling or placement transformation, such as producer and storage placement. $\triangle$: composition of expressions, buffers or ISA operations, such as shifts and masks or an intrinsic sequence. Compound cells use different layers for different parts. Only \weft{} states all four decisions in one layer, so they compose and reach the compiler together.}
\label{tab:interfaces}
\centering\footnotesize
\setlength{\tabcolsep}{3pt}\renewcommand{\arraystretch}{1.15}
\begin{tabularx}{\linewidth}{@{}>{\raggedright\arraybackslash}p{.13\linewidth}*{4}{c}>{\raggedright\arraybackslash}p{.27\linewidth}>{\raggedright\arraybackslash}X@{}}
\toprule
& \multicolumn{4}{c}{Author control} & Reusable & Physical realization \\
\cmidrule(lr){2-5}
Approach & Fields & Arithmetic & Preparation & State & definitions & supplied by \\
\midrule
Halide~\cite{ragankelley2013halide} & $\triangle$ & $\bullet$ & $\lozenge$ & $\bullet\,\lozenge$ & Funcs, update definitions and schedules & Author schedule; compiler lowering \\
TensorIR~\cite{feng2023tensorir} & $\triangle$ & $\bullet$ & $\lozenge$ & $\bullet\,\lozenge$ & Tensor computations and schedules & Author or search schedule; instruction bindings \\
Exo 2~\cite{ikarashi2025exo2} & $\triangle$ & $\bullet$ & $\lozenge\,\triangle$ & $\lozenge\,\triangle$ & Procedures, rewrites and instruction bindings & Author rewrites; instruction bindings \\
Triton CPU~\cite{triton2026cpu} & $\triangle$ & $\bullet$ & $\triangle$ & $\bullet\,\triangle$ & Helpers over logical blocks & Author block sizes; compiler vectorization \\
Mojo~\cite{modular2026simd} & $\triangle$ & $\triangle$ & $\triangle$ & $\triangle$ & Functions over explicit vectors and lengths & Author vector length; compiler legalization \\
Intrinsic C~\cite{intel2026intrinsics} & $\triangle$ & $\triangle$ & $\triangle$ & $\triangle$ & Helpers and templates within an ISA & Author instructions; compiler allocation \\
\midrule
\textbf{\weft{}} & $\bullet$ & $\bullet$ & $\bullet$ & $\bullet$ & Encodings, field helpers, typed computations and level programs & Author levels and parameter values; compiler constructs operand loads, layouts, instructions and state storage \\
\bottomrule
\end{tabularx}
\end{table}

CPU libraries encapsulate deep performance knowledge behind operator interfaces. BLIS separates reusable linear-algebra organization from small kernels, and XNNPACK and FBGEMM supply microkernels and low-precision packing~\cite{vandegeijn2015blis,blis2016,xnnpack2026,fbgemm2026}. GGML maintains quantized kernels for each format, instruction set and, on RISC-V, vector length~\cite{ggml2026llamacpp}. Callers obtain the supplied methods directly, and our change happens inside those kernels, where decoding, arithmetic and register use are held together for each target.

Scheduling languages separate a computation from its schedule, which in Halide chooses where each producer is computed and stored~\cite{ragankelley2013halide}. TensorIR, Tiramisu and Exo extend this separation to tensor programs, data layout and user-defined rewrites~\cite{chen2018tvm,feng2023tensorir,baghdadi2019tiramisu,ikarashi2022exo,ikarashi2025exo2}, and search can choose schedules~\cite{chen2018autotvm,zheng2020ansor,shao2022metaschedule}. Their line cuts organization in two. An algorithm fixes values, and a schedule changes how those values are computed. Field interpretation and arithmetic form determine values, since a 16-bit partial can wrap and single- and double-precision sums differ, so they enter the algorithm as masks, shifts and casts. Reuse and the storage of intermediate state are arranged by the schedule: the loop where a producer is computed, the buffer where it is stored, and the vector width and instructions used on a target. Revising the organization therefore requires coordinated changes to the algorithm and its schedule; a new processor needs a corresponding schedule (Section~\ref{sec:eval-model}).

Block and vector languages make the unit of execution programmable. Triton and Hidet program logical blocks and task mapping, TileLang, Tilus and ThunderKittens add tile operations with storage and layout control, and the experimental Triton CPU backend and GPU-to-CPU compilation bring block programs to CPUs~\cite{tillet2019triton,hidet2023,wang2026tilelang,tilus2026,spector2025thunderkittens,triton2026cpu,han2024cpupotential}. A block's extents answer three questions: which outputs share an input, how much state is carried across the reduction, and how much data is live at once. A GPU backend distributes these values across a thread block. On a CPU the scopes differ: a fast kernel decodes a record once for many output rows, computes a few rows at a time within the 32 vector registers of our x86 target, and keeps each accumulator for the whole reduction. A block sized for sharing exposes more state and live data than the registers hold; a block sized for registers needs additional code to share values beyond it. Mojo exposes explicit vector and kernel interfaces, ISPC maps instances of a scalar program onto lanes, Highway writes length-agnostic vector code with run-time dispatch, and C intrinsics name ISA instructions directly~\cite{godoy2025mojo,modular2026max,pharr2012ispc,highway2026,intel2026intrinsics}. Our change becomes block values, buffers or lane sequences that the author routes to each consumer and keeps alive across intervening work.

\subsection{Organization Is What Computations Observe}
\label{sec:background-observation}
The mechanisms of Section~\ref{sec:background-approaches} say more than their authors mean. A buffer of decoded weights, a producer placed at a loop and a block 128 rows tall express one intention: these rows see the same decoded values. A cast after a sum fixes the result type, while the surrounding expression identifies which products form it. A register carried around a loop makes each update see the result of the last. These intentions specify which computation observes which value; their implementations also commit to buffers, traversal and live block values that must be adapted to a target. Our observation is that the first statement alone carries a kernel's organization: what experts control through these mechanisms can be stated as observed values and update order, while physical storage is derived.

This makes organization programmable. Because the four decisions name no physical storage, an author can define a new format's fields, change a partial's type, share a preparation more widely or extend an accumulator's lifetime, and the other definitions keep their meaning. The same statements give the compiler the facts it needs. Consumers show how long a value must live and how far a preparation pays off, and field ranges show when a wide instruction computes the same narrow result. With the same decisions written in five approaches, adding a second format takes \VNFormatTokens{} tokens in \weft{} and 283--477 in the others (Section~\ref{sec:eval-model}).

Leaving physical storage to the compiler raises two problems that explicit storage used to settle. The first is meaning. The language must define what each consumer sees under every composition of the four definitions: fields prepared once in an outer scope must keep their values when their original memory is later written, a state initialized in an outer scope and updated in an inner one must pass each iteration exactly the previous update, and coupled states, such as the running maximum and sums of online attention, must stay in step (Section~\ref{sec:model}). The second is realization. Fields prepared for many rows and the accumulators of a row group can exceed a core's registers, so the compiler must cut them into slices that run at different times and still deliver what the source defines. Several realizations then compute the same result at different cost; the cheapest depends on the target and on how many consumers share a value (Section~\ref{sec:compiler}).

\section{The Weft Programming Model}
\label{sec:model}
This section gives organization a meaning independent of physical storage, answering Section~\ref{sec:background-observation}. Computation levels place typed calculations and values in separate scopes for field interpretation, arithmetic form, preparation scope and state lifetime. We compose a complete projection (Section~\ref{sec:model-syntax}), define its semantics (Section~\ref{sec:model-semantics}), then change one decision while reusing the other definitions (Section~\ref{sec:model-decisions}).

\subsection{Syntax}
\label{sec:model-syntax}
\begin{figure}[!t]
\centering\includegraphics[width=\linewidth]{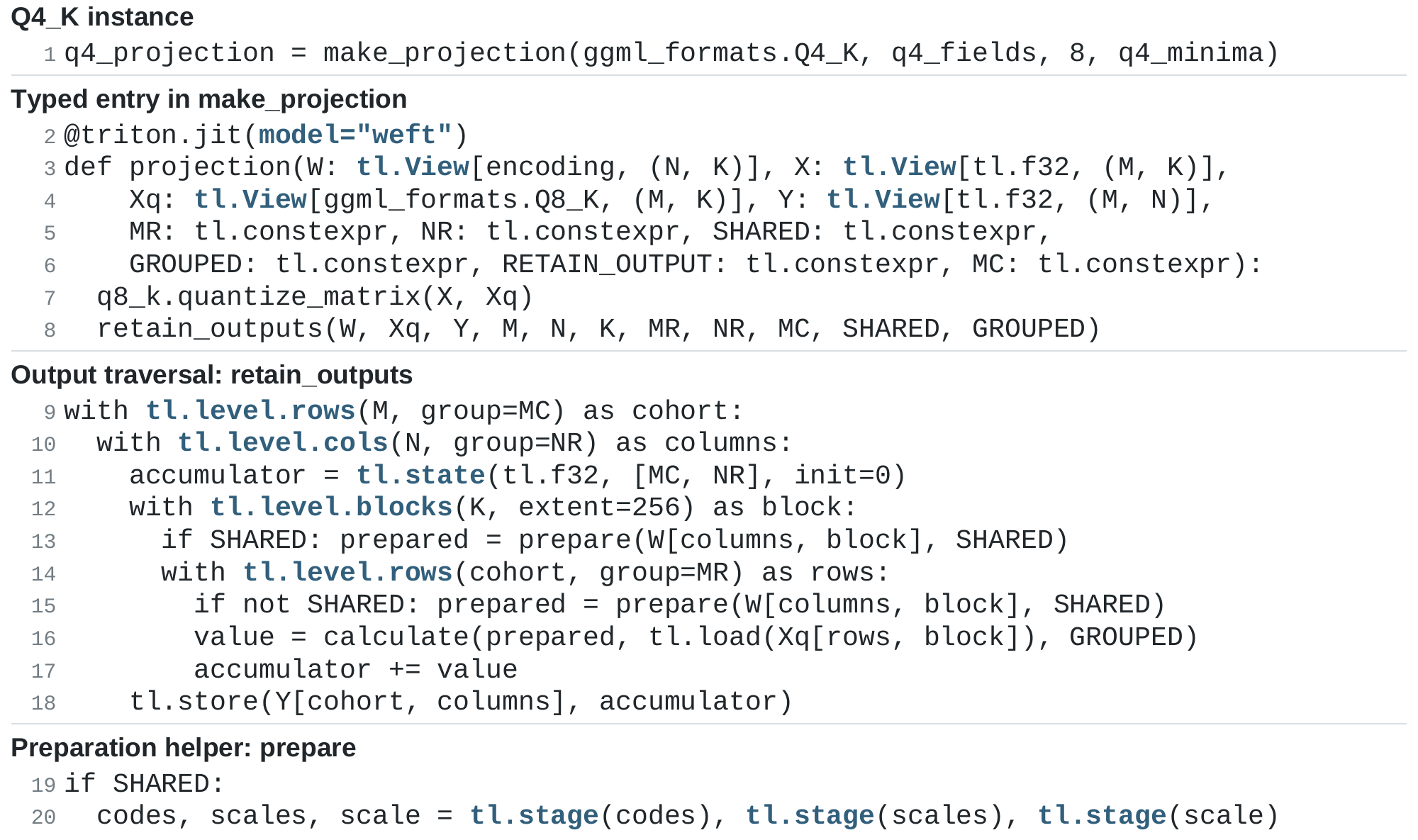}
\caption{The Q4\_K projection with \code{RETAIN\_OUTPUT=True} and \code{MC=MR}. The factory binds the format; the entry quantizes activations and calls the output traversal. Both preparation branches are shown: \code{SHARED} calls \code{prepare} at the input-block level and stages its fields; local preparation calls it inside each row group without staging. The last panel shows only the main fields' staging. Other helper code, imports, defaults, alias declarations and the alternative traversal are omitted. Numbers identify displayed lines.}
\label{fig:program}
\Description{Real Triton entry and a constexpr-selected output traversal show column, block and row levels, preparation calls and initialized output state.}
\end{figure}

Figure~\ref{fig:program} composes a complete Q4\_K projection. Its entry quantizes activations to Q8\_K, then an output traversal initializes \code{accumulator} to zero for the current rows and columns. For each 256-element input block, \code{prepare} obtains weight fields and \code{calculate} combines them with activations; the accumulator receives the contribution. Outputs are stored after all blocks. The Python factory \code{make\_projection} binds the Encoding and format helpers.

The positions of these calls matter as much as the calls. \code{SHARED} selects whether \code{prepare} serves a few output rows or all rows sharing an input block, while the accumulator outlives each input block. The constructs below make both the computation and these positions programmable.

\begin{figure}[!t]
\centering
\begin{subfigure}[t]{.49\linewidth}\centering\includegraphics[width=\linewidth]{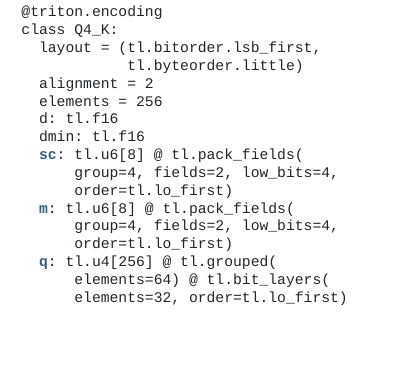}\caption{Fields and storage.}\end{subfigure}\hfill
\begin{subfigure}[t]{.49\linewidth}\centering\includegraphics[width=\linewidth]{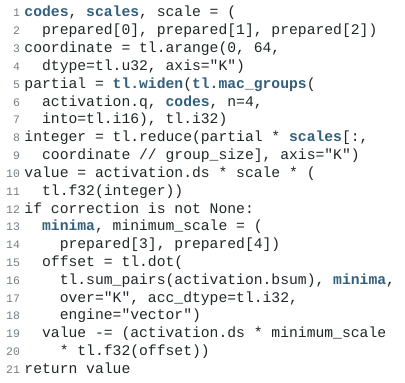}\caption{The calculation helper.}\end{subfigure}
\caption{Storage interpretation and numerical computation meet in typed fields. (a) The Q4\_K encoding names codes, integer scales, minima and record factors. (b) The body of \code{calculate} with \code{GROUPED=True} weights each widened partial by its coordinate's scale before reducing the record. The factory binds \code{group\_size} and \code{correction}; the minima offset completes the returned contribution. Blue follows weight fields and partial types; \code{activation.*} belongs to Q8\_K.}
\label{fig:extensions}
\Description{Actual encoding and helper excerpts show packed fields, grouped products, widening, coefficient selection by coordinate, the record reduction, the floating-point factors and the correction.}
\end{figure}

Field interpretation starts from what the stored bits mean. \code{tl.View[E, shape]} assigns logical coordinates and an Encoding to external memory, and the Encoding relates each field's coordinates to bytes and bits in a record; we call this relation its field map. Masks and shifts would leave the field boundaries for analysis to recover. Figure~\ref{fig:extensions}(a) instead declares Q4\_K codes and coefficients at group and record granularity, whose domains differ from one another and from the computation that reads them. Computations use these typed fields without rewriting unpacking; the compiler uses their field map to construct loads. An Encoding describes storage, and quantization is a separate program step.

Arithmetic form is stated in the calculation of Figure~\ref{fig:extensions}(b), which fixes each partial's members and type. A value's type records its element type and logical axes. \code{tl.mac\_groups(a, b, n=4, into=t)} multiplies corresponding elements and forms a result of type \code{t} for every four products, retaining the grouped axis with one coordinate per group. One operation holds the members, their pairing and the wrap boundary; a cast after a sum leaves membership and pairing to the surrounding expression. The author can form \code{i16} partials and widen them or form \code{i32} partials directly. Each partial's coordinate selects its integer scale, separating the four-product group from the format's 32-element coefficient group. Reducing the group axis leaves one contribution per row and output column; scaling and offset correction complete Equation~\eqref{eq:group}. Pointwise operations align axes by identity, so equal lengths on different axes do not make operands compatible.

Preparation scope and state lifetime require logical places for values and updates, and \code{tl.level} provides those places. A level traverses a logical domain in regions of a chosen size: \code{blocks(K, extent=256) as block} executes its body once per input block, and \code{block} names that interval, not a register or hardware tile. Regions nest through their axes: \code{rows(cohort, group=MR)} traverses row groups within the outer \code{MC}-row group named by \code{cohort}, even though column and input-block levels intervene. The choices tied to one block size in Section~\ref{sec:background-approaches} are now separate: shared preparation serves \code{MC} rows, calculation handles \code{MR} rows at a time, and the accumulator persists across all input blocks.

Levels also own values, which settles who consumes prepared fields and how long an output lasts. \code{tl.stage(e)}, called in a level or its helper, fixes prepared fields for that level instance as a snapshot; nested computations reuse it, and later writes to the original storage do not change it. The author fixes its owner and observations while leaving storage placement and the number of reads and decodes to the compiler. Staging fields at the input-block level lets row groups share them; preparation inside each row group stays local. \code{tl.state(t, shape, init=e)} initializes state at each instance of its owning level for nested computations to update, so a column-level accumulator persists across input blocks. Table~\ref{tab:syntax} summarizes how these definitions guide the physical realization, including \emph{operand supply}: how prepared fields are produced and delivered to their arithmetic consumers.

\begin{table}[!t]
\caption{The four decisions, the constructs that state them, and what the compiler constructs from each. Levels supply the logical scopes; ordinary control and helpers compose the definitions into complete kernels.}
\label{tab:syntax}
\centering\small\setlength{\tabcolsep}{3pt}
\begin{tabularx}{\linewidth}{@{}p{.16\linewidth}p{.22\linewidth}XX@{}}
\toprule Decision & Source form & Author specifies & Compiler constructs\\\midrule
Field interpretation & View and Encoding & Fields, coordinates, field map & Reads, decoding and operand slices\\
Arithmetic form & Typed grouped operations and arithmetic & Group members, result type and coefficient application & Equivalent vector and matrix operations\\
Preparation scope & \code{tl.stage} & Snapshot owners and consumers & Operand supply\\
State lifetime & \code{tl.state} & Initializers and updates & State representation\\
Logical scopes & \code{tl.level} & Logical regions and update order & Physical partitions and register use\\
Composition & Control flow and helpers & Dependencies, effects and composition & Ordered execution and reusable lowering\\
\bottomrule
\end{tabularx}
\end{table}

Ordinary control flow and just-in-time (JIT) compiled helpers compose these constructs. Source parameters, including \code{tl.auto}, receive bindings before target compilation. Each binding defines a program under Section~\ref{sec:model-semantics}: it can change group sizes, initialization placement or snapshot consumers, and hence the work or numerical results. The compiler implements that bound program. Appendix~\ref{app:language-binding} gives the API conventions and binding details.

\subsection{Semantics}
\label{sec:model-semantics}
Two parties restructure a \weft{} program: an author moves \code{prepare} to another level or changes a group's result type, and the compiler partitions a level or computes a narrow result with wide instructions. Both need a definition of the outcome that names no particular realization, and the semantics below provides it once source parameters and constexpr branches are bound.

A value has a type $\tau=\langle t,A,\sigma\rangle$ recording element type $t$, ordered axis identities $A$ and declared extents $\sigma$, with coordinate domain $D(\tau)=\prod_k[0,\sigma_k)$. We write $v(c)$ for its value at coordinate $c$ and $\nu_v(c)$ for whether $c$ is active. An active coordinate belongs to its region and is enabled by its predicate. A tail is an incomplete final region; it changes activity while leaving the type as declared: pointwise operations align identical axes and require their operands to be active, and reductions and contractions combine only active terms on the named axes.

Equation~\eqref{eq:group} leaves the arithmetic form of intermediate results open. \weft{} specifies them separately: the projection forms four-product partials within the larger coefficient groups, and \code{into} gives each typed group's integer result type and thus its width $w$. With other coordinates fixed, let $G_j$ be typed group $j$ along the grouped axis. Equation~\eqref{eq:model-group} sums the active products mathematically, maps the sum modulo $2^w$ into the result type's range with $\operatorname{wrap}_w$, and makes the group active when at least one input pair is active:
\begin{equation}
p_j=\operatorname{wrap}_{w}\!\left(\sum_{i\in G_j:\nu_a(i)\land\nu_b(i)}a_ib_i\right),\qquad
\nu_p(j)=\bigvee_{i\in G_j}\bigl(\nu_a(i)\land\nu_b(i)\bigr).
\label{eq:model-group}
\end{equation}
A group with no active input stays inactive, and later reductions skip it. Since the definition starts from the mathematical sum, it names no intermediate width or instruction sequence. For Q4\_K, the sum of four \code{u4}$\times$\code{i8} products lies in $[-7680,7620]$, so \code{i16} represents it exactly and gives the same value as \code{i32}. Width affects the value when overflow is possible: four products $(-128)(-128)$ sum to $65536$; an \code{i16} group yields $0$, also $0$ after widening, while \code{i32} yields $65536$. The compiler can therefore use wide instructions for an exact narrow result and preserves the declared wrap otherwise.

Sharing a value requires every consumer to receive the same number, so numerical choices take effect where the program makes them. A conversion applies its declared wraparound, rounding or saturation at its source position. Floating-point permissions are local. Reductions and contractions permit their specified internal associations, and eligible same-precision, single-use multiply--add expressions can contract to fused multiply-add (FMA). Each choice is made once per dynamic operation and result coordinate, and none crosses a conversion or a successive state update: one block's reduction may be associated as permitted, while two blocks' updates to a floating-point state stay separate and in order.

Prepared fields must retain the meaning required by Section~\ref{sec:background-observation} even after memory changes. Moving \code{prepare} moves a read in time: a load reads current storage and produces a value unaffected by later writes, and a staged snapshot holds that value for every consumer in its level instance. The compiler chooses the physical reads and decodes that deliver it. Whether two reads agree depends on intervening writes, so effects are tracked down to individual fields. Stores update active coordinates and preserve other fields and padding; conflicting accesses retain source order, including updates to fields sharing a packed container. Parameters in one \code{alias\_groups} group may overlap, and different groups promise disjoint byte spans; the projection places \code{W}, \code{X}, \code{Xq} and \code{Y} in four groups, so a store to \code{Y} leaves the other three unchanged.

An iteration must also see the right version of state initialized outside it. In Figure~\ref{fig:program}, the column level initializes the accumulator; the inner block level adds each block's contribution and passes the updated value to the next input block. The same variable is \emph{state} at the column level and a \emph{carry} at the block level; prepared fields enter each row group as the block level's read-only snapshot. Three rules define visibility, active intervals and the passage of updates between instances.

Scope comes first. An initializer at the block level that mentioned the accumulator would see its value on entry to that level, while the body sees the value passed from the previous block. Write a level partitioning domain $D$ by step $h$ as $\operatorname{level}(D,h,S,T,B)$, with state initialization $S$, staged preparation $T$ and body $B$. Let $\Gamma_0$ record entry types, $p$ the current interval, $C$ the enclosing variables reassigned by the body, and $\Sigma,\Theta$ the new state and staged names. The judgment $\Gamma\vdash B:C\triangleright\epsilon$ says that, under types $\Gamma$, $B$ produces carries of types $C$ with effects $\epsilon$. The rule requires
\begin{equation}
\frac{\begin{gathered}
\Gamma_0,p\vdash S:\Sigma\triangleright\epsilon_S\qquad
\Gamma_0,p\vdash T:\Theta\triangleright\epsilon_T\\
\Gamma_0,p,C,\Sigma,\Theta^{\mathrm{ro}}\vdash B:C\triangleright\epsilon_B
\end{gathered}}
{\Gamma_0\vdash\operatorname{level}(D,h,S,T,B):\Gamma_0
\triangleright\epsilon_S\cup\epsilon_T\cup\epsilon_B}.
\label{eq:level-rule}
\end{equation}
Both initializers use the entry environment, the current interval and their own preceding definitions, excluding new definitions in the other initializer or body. Enclosing variables denote their entry values there; the body receives the current carries. The superscript $\mathrm{ro}$ makes snapshots read-only. Carry updates preserve element types, axes and extents, so the conclusion retains the outer types $\Gamma_0$ and combines the effects. Return paths must match the enclosing helper's signature.

Each instance then processes an active interval: with origin $o$ and active length $n$ from the nearest enclosing region on the same axis, a step $h>0$ gives $q=\lceil n/h\rceil$ instances, and instance $j$ keeps declared extent $h$ while its active predicate selects only $I_j=[o+jh,\ o+\min((j+1)h,n))$. The outermost domain starts at zero.

Finally, let $\rho_0$ hold the values captured on entry, $c_j$ the carry received by instance $j$ and $\mu_j$ its incoming memory; $c_0$ contains the entry carry values. The symbol $\oplus$ extends an evaluation environment with a region or values. Each instance executes $S$, then $T$, then the body with their results and the current carry:
\begin{equation}
\begin{aligned}
\langle S,\rho_0\oplus I_j,\mu_j\rangle&\Downarrow(s_j,\mu^S_j),\quad
\langle T,\rho_0\oplus I_j,\mu^S_j\rangle\Downarrow(t_j,\mu^T_j),\\
\langle B,\rho_0\oplus I_j\oplus c_j\oplus s_j\oplus t_j,\mu^T_j\rangle
&\Downarrow\operatorname{Normal}(\rho^B_j,\mu_{j+1}),\quad c_{j+1}=H(\rho^B_j).
\end{aligned}
\label{eq:state}
\end{equation}
Here $\Downarrow$ denotes completed evaluation; $\operatorname{Normal}(\rho,\mu)$ marks a body that completes without returning from its helper. The \emph{handoff} $H$ selects the body's updated carries for the next instance. Captures stay fixed while memory advances, so initializer loads read memory at their ordered positions. The level returns $c_q$ and the final memory, an empty domain returns its entry carry and memory without running an initializer, and an early return leaves the nearest helper and skips the remaining execution. In the alternative \code{update\_outputs} traversal, each block's load of \code{Y} reads the previous block's store, preserving the sequence of additions. Coupled states need no further rule: statement order fixes their dependencies before handoff, as Section~\ref{sec:model-decisions} shows for attention.

Together these rules define each value by its coordinates and its position in the program, never by where the compiler keeps it, so a compiler may keep a value in any form as long as every consumer receives what the rules assign. Appendix~\ref{app:semantics-closure} proves by induction on statements and level instances that composing helpers and control preserves the specified types, visibility and effect order. Each edit in the next subsection therefore yields a defined program, and Section~\ref{sec:compiler} uses the same properties to partition computation and select target operations.

\subsection{Changing One Decision}
\label{sec:model-decisions}
With numerical behavior and execution order defined, an author can change one part of a kernel and know what that change affects.

\begin{figure}[!t]
\centering\includegraphics[width=\linewidth]{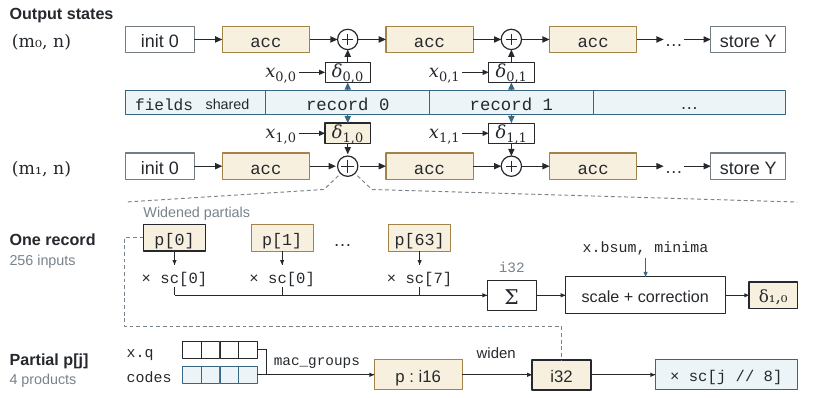}
\caption{Independent decisions compose in one projection. Top: output coordinates share each prepared record and keep separate accumulator chains. Middle: the widened partials receive their integer coefficients before the record reduction and floating-point scaling. Bottom: four products form an \code{i16} partial, which widens before coefficient application; eight such partials share one scale. Blue denotes fields and ochre denotes partials or state.}
\label{fig:model}
\Description{A shared snapshot supplies independent output-state chains. Nested views expose the record's finite-width partials, their coefficients and the output updates.}
\end{figure}

\noindent\textbf{Field interpretation.} A format enters a kernel through its Encoding and field helper. \code{make\_projection} defines preparation, calculation and output traversals once and captures the format's Encoding, field helper, coefficient grouping and optional correction. Q6\_K, GGML's six-bit weight format, supplies centered codes and a different coefficient grouping; Q4\_K supplies its minima correction. Traversals pass prepared fields without inspecting them, and preparation creates correction fields only when needed. A new format therefore reuses the traversals, and a traversal change reuses the formats.

\begin{figure}[!t]
\centering\includegraphics[width=\linewidth]{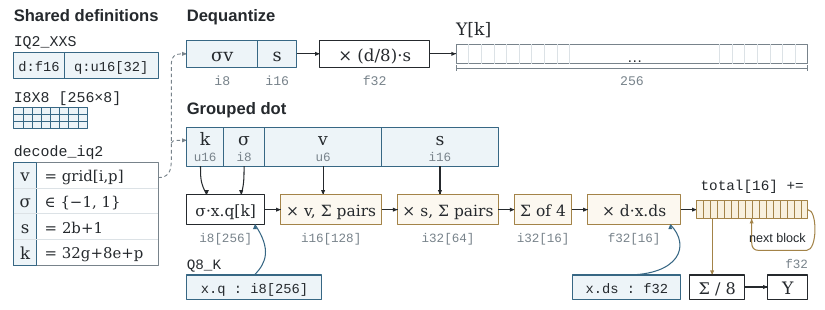}
\caption{One IQ2\_XXS decoder serves two computations. Dashed links instantiate a shared definition; solid arrows carry values. Blue denotes input fields; ochre denotes partials and accumulated state. Dequantization applies scales elementwise; dot combines them with integer partials and successive state updates. Counts are per 256-element record.}
\label{fig:definition-reuse}
\Description{A shared decoder produces magnitudes, signs, scales and coordinates for dequantization and grouped dot consumers with different arithmetic and state.}
\end{figure}

Field definitions also cross computations. In Figure~\ref{fig:definition-reuse}, the decoder for IQ2\_XXS, a 2-bit GGML format, returns magnitudes, signs, scales and coordinates to two consumers with different needs. Dequantization applies signs and scales elementwise and stores floating-point values. Dot keeps magnitudes unsigned, moves signs to bounded activations through $(\sigma v)x=v(\sigma x)$, and accumulates scaled integer partials. Both instantiate the same decoder, and each chooses its own arithmetic and state lifetime. Moving to another target reuses definitions in the same way: a port can retain a program, rebind its parameters or select a numerical variant over the same definitions. Changing the row group, for example, resizes the accumulator while retaining the field interpretation and correction.

\noindent\textbf{Arithmetic form.} The partial type is one choice: \emph{direct} accumulation forms \code{i32} partials, while \emph{grouped} accumulation forms \code{i16} partials and widens them. Equation~\eqref{eq:model-group} defines both, and the exact four-product groups here can use the same dot instructions. Where coefficients are applied is another: \emph{whole-block weighting} scales the partials and then reduces a record once; \emph{subgroup traversal} visits its coefficient groups and adds each weighted sum to an integer state, and Section~\ref{sec:eval-compiler} studies the compilation of this form.

\noindent\textbf{Preparation scope.} In Figure~\ref{fig:model}, several outputs use the prepared fields of one weight record, so preparation cost depends on which rows consume each set of prepared fields. The \code{SHARED} binding selects whether \code{prepare} runs for each row group or at the input-block level, where its returned fields are staged. The decoder and \code{calculate} stay unchanged; the edit determines which rows share the snapshot.

\noindent\textbf{State lifetime.} A \emph{per-block update} adds each input block's contribution to \code{Y} in memory; a \emph{retained output} carries an accumulator across input blocks and stores it at the end.

Other computations ask more of their state than the projection's successive additions. Online attention~\cite{dao2022flashattention} stages the query for reuse across key blocks and retains a maximum $m$, normalization sum $\ell$ and output numerator $o$. These states are coupled: a new block may raise the maximum, and both accumulated quantities must then be rescaled by the same factor. For current scores $Z$ and values $V_b$, the update is
\begin{equation}
\begin{aligned}
m'&=\max(m,\operatorname{rowmax}Z),&\alpha&=\exp(m-m'),&P&=\exp(Z-m'),\\
\ell'&=\alpha\ell+\operatorname{rowsum}(P),&o'&=\alpha o+PV_b.&&
\end{aligned}
\label{eq:model-attention}
\end{equation}
The body computes $\alpha$ from the old $m$ and new $m'$, then updates $\ell$ and $o$; the current block's $P$ uses the new maximum. Ordinary statement order preserves these dependencies before the states pass to the next block. Inactive keys contribute to no maximum, sum or matrix product.

Welford statistics~\cite{welford1962variance,chan1983variance} compose differently. Each block independently computes its active count, mean and sum of squared deviations $(n_b,\mu_b,M_{2,b})$, and a JIT helper then merges that block summary into the running one. Attention's block contribution $P$ already depends on the updated maximum; Welford's block statistics are independent of the running summary, which only the merge reads. Both recurrences update typed state tuples under the same scope, activity and ordering rules, within the levels and helpers the projection already uses. Appendix~\ref{app:semantics} expands the Welford recurrence and shows how it instantiates the composition rules.

A CPU offers limited registers and a fixed set of instructions, and these programs deliberately leave open how their snapshots, partials and accumulators fit within them. Section~\ref{sec:compiler} builds that execution from their fields, types, scopes and consumers.

\section{Compiling Weft Programs}
\label{sec:compiler}
Physical realization, the second problem of Section~\ref{sec:background-observation}, has two tasks. The first is capacity: shared snapshots and accumulators carried across input blocks can exceed a core's registers, so they execute in slices at different times. The second is selection: equivalent realizations divide cost differently among preparation, arithmetic and intermediate storage. Field, group and update semantics establish numerical equivalence; consumers establish what must survive, how long, and how many uses amortize preparation. Section~\ref{sec:compiler-architecture} presents the architecture; Sections~\ref{sec:compiler-capacity} and~\ref{sec:compiler-selection} develop capacity and selection.

\subsection{Compiler Architecture}
\label{sec:compiler-architecture}
Field maps, partial types, preparation scopes and state updates must remain visible together when choosing a target realization. Early vector expansion would fix widths and layouts and scatter groups before alternatives could be compared. The compiler keeps these definitions in Canonical Kernel IR, a target-independent intermediate representation (IR), until a backend with knowledge of target resources constructs the machine program. Method definitions compose above this boundary; each target realizes them below it.

\begin{figure}[!t]
\centering\includegraphics[width=\linewidth]{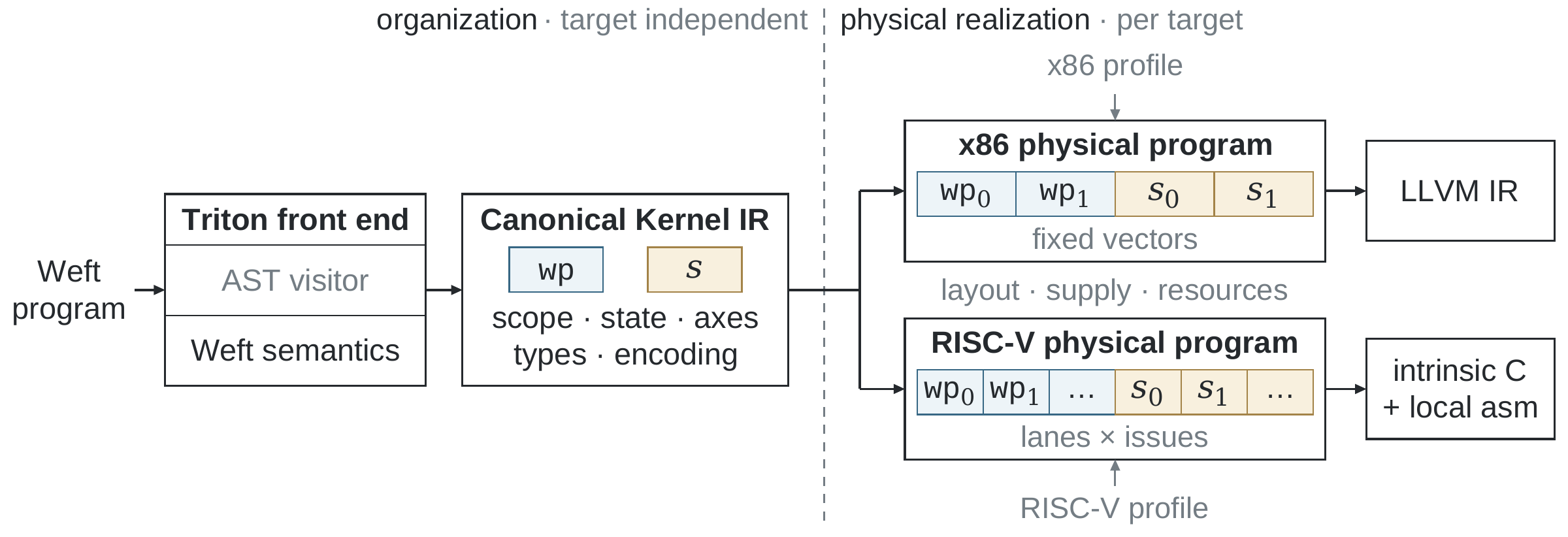}
\caption{Canonical Kernel IR separates organization from physical realization. Each target constructs a physical program using its ISA and resources. Blue operands and ochre state illustrate physical slices of logical values. x86 emits LLVM IR; RISC-V emits intrinsic C and local assembly.}
\label{fig:compiler}
\Description{A shared Triton front end produces Canonical Kernel IR, followed by separate x86 and RISC-V physical realization and native emission paths.}
\end{figure}

The accumulator in Figure~\ref{fig:program} marks the boundary between the two levels. In Canonical IR it is one logical \code{[MC, NR]} state initialized once and updated by each input block in turn, and the input fields beside it retain their field maps and preparation scopes. In the physical program the same state occupies several \emph{fragments}, pieces of a logical value assigned to registers or buffers; input reads are arranged to feed them, and selected instructions update them. Figure~\ref{fig:compiler} shows this path.

We write $\mathcal C_\beta$ for the bound Canonical program and $\mathcal P$ for the same computation expressed by the core rules of Section~\ref{sec:model-semantics}. State initialization, staged preparation and the body occupy separate regions, which keeps the initial value of a state distinct from its carried updates, and enclosing variables pass explicitly through body updates. The verifier checks types, axes, domains, results and declared effects, and IR dominance ensures each use can see its definition.

Physical realization then follows target resources. x86's Advanced Vector Extensions 512 (AVX-512) and Advanced Matrix Extensions (AMX) provide fixed-width vectors and tile matrix operations. The backend uses standard MLIR dialects~\cite{lattner2021mlir}, with LLVM selecting instructions and allocating registers. The RISC-V vector extension (RVV) leaves vector length to the processor, while SpacemiT's IME and IME2 matrix instructions operate on packed fragments. This backend therefore plans register grouping and fragment conversion in a dedicated Physical IR. Both backends track each fragment's logical coordinates and account for conversion work and live storage before emission, optimizing transfers together with arithmetic. Appendix~\ref{app:implementation} gives the interfaces, thread execution and implementation size.

\subsection{Capacity: Partitioning Snapshots and State}
\label{sec:compiler-capacity}
\begin{figure}[!t]
\centering\includegraphics[width=\linewidth]{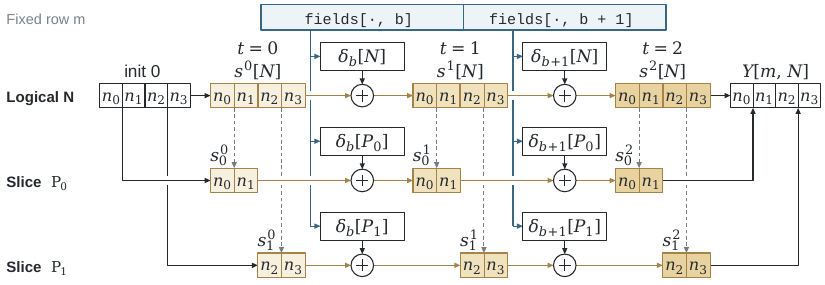}
\caption{One logical state, several physical slices. Within a fixed row group and input block range, disjoint output slices $P_0,P_1$ begin with the corresponding initial values, consume the matching coordinates of the shared prepared fields and apply the same successive state updates. Their stores return results to the original coordinates. Blue denotes prepared fields; ochre denotes state.}
\label{fig:scope-lowering}
\Description{A shared snapshot and output state are split into disjoint coordinate slices, each tracing the same initialization, state updates and final stores.}
\end{figure}

Split the projection by output columns, as in Figure~\ref{fig:scope-lowering}. Slice $P_0$ takes some columns and $P_1$ the rest. Each slice needs the initial values of its columns, the weights of its columns, the activations, every input block in source order and, at the end, stores to its own outputs. Activations carry no output-column axis, so both slices use them unchanged. Nothing on this list requires the whole snapshot or the whole accumulator to reside in registers together. Logical sharing and state lifetime determine what each computation observes; where the values reside between observations is free for the compiler to decide.

A consumer in a slice must receive the value it would have observed in the source. The compiler can retain the snapshot, recompute it from saved immutable operands with the same numerical evaluation, or reread storage near the use, and the program's reads and writes decide which of these are legal. A counterexample shows why a reread is conditional: if a program prepared a record and overwrote that storage in place before consuming it, a reread would return the new bytes, so construction must retain the snapshot or recompute from the saved operands. The projection has no such write. It reads \code{W} and writes \code{Y} in disjoint alias groups, so a consumer can reread the slice it needs. A stage means the same thing in both programs: it fixes the observed value and its consumers, while the number of physical decodes and the size of any resident buffer remain for the compiler to determine.

\Needspace{7\baselineskip}
State needs a different guarantee, because its value changes as a slice runs. Each slice must equal the original state at its columns after the same number of updates. Let $s^t[N]$ be the source state after $t$ updates, $s_i^t$ slice $i$ after its own $t$th update, and $N=\biguplus_iP_i$ a disjoint column partition. Writing $R_P$ for restriction of values and active coordinates to $P$, construction maintains the invariant from initialization:
\begin{equation}
s_i^t=R_{P_i}s^t,\qquad s_i^0=R_{P_i}s^0.
\label{eq:state-slicing}
\end{equation}
The index $t$ belongs to each slice separately. $P_0$ may complete its updates before $P_1$ begins, and the two never need to reach the same $t$ together, which is how a logical state larger than the register file can execute one slice at a time.

Because slices advance separately, the remaining obligations concern what they still share. A pure initializer can compute just the current slice, while an effectful initializer executes once at its source event and supplies the resulting pieces. A shared scalar condition uses completed inputs and chooses the same path for affected slices, and a condition or gather that needs several slices receives their values before it executes. Splitting output columns retains every input block's contribution to each selected output, whereas splitting a reduction axis changes how partials combine and needs a separate numerical argument. Four rules exclude the errors that would break the invariant.

\begin{enumerate}
\item\label{rule:free-axis}\textbf{Restrict a free axis, along which output coordinates are independent.}
Computing only some coordinates goes wrong when a result or a branch depends on the coordinates left out. Between reads and writes, the compiler may compute only a selected set of coordinates on axis $a$ when pointwise projections retain that coordinate, combining operations reduce other axes, and scalar control and loop bounds do not depend on the values, activity or extent being restricted. Other dependencies receive the required producer coordinates explicitly. Reads follow Rule~\ref{rule:prepared} and writes Rule~\ref{rule:effects}. Appendix~\ref{app:semantics-preservation} proves that restriction before or after the computation gives the same result.

\item\label{rule:prepared}\textbf{Supply the observed value.}
A reread after an overlapping write would hand the consumer a value the source never gave it. Each consumer therefore receives a retained snapshot, a pure recomputation from saved operands using the same numerical evaluation, or a reread of the needed storage. A reread requires unchanged addresses, decoding and active coordinates, with no intervening write that may overlap the accessed region. A saved snapshot or its saved immutable operands remain valid when the original storage changes.

\item\label{rule:active}\textbf{Preserve the active domain.}
A physical fragment can hold coordinates outside the source domain, and they must neither change a result nor fault. Inactive terms are excluded before a reduction or group combines them, and stores are masked with the source predicate. Padding performs no invalid memory access or trapping/undefined arithmetic. An empty level executes no initializer and returns its incoming carry and memory.

\item\label{rule:effects}\textbf{Deliver dependencies and effects.}
Splitting one source event across slices can lose, repeat or reorder it. Inputs needed from other slices are assembled or transferred before use. An effectful shared event executes once after its required slices complete; a pure shared decision may be repeated with the same inputs and numerical evaluation. Each active source store, identified by its event and coordinate, executes once, and conflicting accesses retain source order. No access to a packed container intervenes in its read--modify--write. A return waits for preceding effects before leaving its helper.
\end{enumerate}

Each rule is local, while a kernel's result depends on all of its slices, effects and numerical evaluations together. The theorem states that result for the whole program. Fix an entry $\iota$ containing View bindings, inputs and initial memory. $\operatorname{Beh}(\mathcal P)$ collects the observations of permitted terminating source executions from $\iota$; floating-point permissions can admit several results. A map $\phi$ records the source value, event and coordinates represented by each physical fragment. For an execution $\chi$, $\operatorname{Obs}(\chi)$ combines split writes by these identities and retains final visible memory, returned values and the store trace, ignoring private transfers. Independent events may exchange order. A source execution uses the identity representation; Appendix~\ref{app:semantics-preservation} defines both observations and behaviors.

\begin{wefttheorem}[Partition preservation]\label{lem:partition}
Let $\mathcal C_\beta$ correspond to the well-typed core program $\mathcal P$, and construct the physical program $\mathcal L(\mathcal C_\beta)$ using Rules~\ref{rule:free-axis}--\ref{rule:effects}. Suppose each primitive realizes its declared operation or a proved-equivalent implementation on its operand domain, including the exact widening of Section~\ref{sec:compiler-selection} (Equation~\eqref{eq:exact-width}). Fix an entry $\iota$ of valid View bindings, inputs and initial memory, with physical entry values related by $\phi$, and take $\operatorname{Beh}(\mathcal P)$ at that entry. Every terminating execution $\chi$ of $\mathcal L(\mathcal C_\beta)$ from $\iota$ satisfies
\[
\operatorname{Obs}(\chi)\in\operatorname{Beh}(\mathcal P).
\]
\end{wefttheorem}

\begin{proof}[Proof sketch]
A physical realization may run slices in a different order from the source and leave them at different update indices. Construction preserves data dependencies, control dependencies and the order of conflicting accesses, including packed read--modify--writes, so exchanging independent events reaches source-event order without changing any value read or the final memory. Values are then compared in that order: Rule~\ref{rule:prepared} supplies the source inputs, the free-axis restriction lemma (Lemma~\ref{lem:free-axis}) preserves each pure computation, and induction gives Equation~\eqref{eq:state-slicing}. Exact fusions rely on their proved equivalences, each floating-point operation uses one permitted evaluation for every consumer, active predicates exclude padding, effectful shared events execute once, and each event--coordinate pair is stored once.
\end{proof}

This guarantee leaves the compiler free to choose supply and storage. In the implementation, the Canonical verifier checks structural conditions, axis, memory-access and lifetime analyses establish the construction premises, and the backends generate the fragments and ordered transfers. Differential execution tests check their composition on snapshots, aliases, tails, state updates and numerical boundaries. Appendices~\ref{app:semantics-preservation} and~\ref{app:semantics-implementation} give the full event-based induction and connect its premises to implementation checks.

With legality settled, consumers guide what to supply. A field map identifies which parts of a prepared record each consumer needs, and preparation scope shows where a fragment can be built once for several consumers; the fragment's lifetime determines whether to retain it or supply smaller pieces near each use.

\subsection{Selection: Choosing a Physical Realization}
\label{sec:compiler-selection}
A slice that fits the machine still has to become instructions. The governing principle is to represent a value for the operations that consume it, for as long as they need it, and the program's definitions identify both. Source facts establish legal alternatives in each case. Operand-supply and state choices then compare preparation, arithmetic and storage costs. Three cases follow, one for each decision that leaves the compiler a choice: exact arithmetic for arithmetic form, operand supply for preparation scope, and state representation for state lifetime. Field interpretation enters all three through field maps, which locate each operand in the stored record.

\begin{figure}[!t]
\centering
\begin{subfigure}[t]{.49\linewidth}\centering\includegraphics[width=\linewidth]{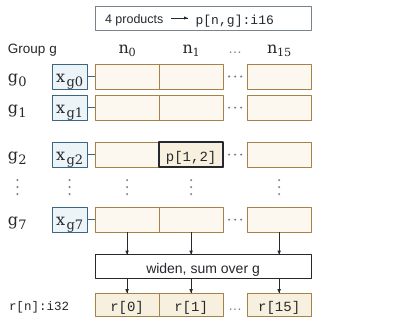}\caption{Logical axes.}\end{subfigure}\hfill
\begin{subfigure}[t]{.49\linewidth}\centering\includegraphics[width=\linewidth]{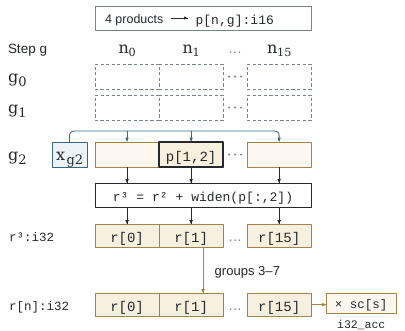}\caption{RISC-V output lanes.}\end{subfigure}
\caption{A grouped multiply--accumulate (MAC) realization for encoded fields. Typed partials $p[n,g]$ widen and reduce over $g$, leaving $r[n]$. Independent outputs occupy vector lanes; successive group steps consume one activation group and update separate output sums. Blue marks activation groups; ochre marks partials and state. The outlined partial identifies corresponding logical and physical coordinates; dashed rows have already been consumed.}
\label{fig:layout}
\Description{Logical output-by-group partials map to output lanes and successive group instructions, preserving the partial type before wide accumulation.}
\end{figure}

Figure~\ref{fig:layout} follows partials $p[n,g]$ within one coefficient group: $n$ identifies an output and $g$ a four-product group, and widening and summing over $g$ gives each output's $r[n]$. Output coordinates are independent, partials along $g$ must combine, and activations lack the output-column axis, so one activation can serve several columns. The RISC-V realization of Figure~\ref{fig:layout} therefore places outputs in lanes: each step uses one activation group to update several outputs, consumes the narrow partials and retains wide sums. A scalar-output dot has no free output axis and can instead place reduction terms in lanes. Field maps then locate each lane's operands in record bits: activations broadcast to several lanes, while weights provide different values per output. Propagating these relations through operations yields compatible operand and accumulator layouts, with explicit conversions where needed. Coordinate maps connect these layout decisions~\cite{layouts2026,nvidia2026cute}, and the CPU realization also assigns groups to successive instructions.

The first case is arithmetic. The realization above computes each group at its declared width. A wide dot can replace it where the two agree, and that depends on three connected facts: field ranges bound the operands, the typed group gives its members and width $w$, and the consumers show who reads the result. If each mathematical group sum fits signed $w$ bits, wrapping leaves it unchanged and widening preserves it exactly. Writing $\nu_i=\nu_a(i)\land\nu_b(i)$ for active products, for $W\ge w$ we have
\begin{equation}
\operatorname{wrap}_W\!\left(\sum_j\operatorname{widen}_W(p_j)\right)
=\operatorname{wrap}_W\!\left(\sum_j\sum_{i\in G_j:\nu_i}a_ib_i\right).
\label{eq:exact-width}
\end{equation}
Four Q4 products, each a \code{u4} weight times an \code{i8} activation, fit \code{i16}; four products of centered six-bit codes and 8-bit activations also fit, in $[-16256,16384]$. A wide dot can therefore implement the widening reduction while preserving later conversions and updates. A group that may overflow retains its declared wrap, and a separate consumer of a narrow result still receives that result.

\weft{} establishes this range at the source operation, where these facts are intact. During x86 instruction selection, a signed dot can become an unsigned dot minus a bias correction, and separate interval estimates for the two terms lose the correlation that bounds their difference. \weft{} instead proves the range at the grouped operation, traces immutable snapshots to their inputs and keeps an equivalent wide result alongside the declared narrow value. A later widening uses that result, and an exact single-use grouped--widen--sum chain can reuse ordinary dot realization, avoiding truncation and sign extension introduced solely by lost range information.

The second case is operand supply, where the number of consumers determines how preparation is amortized. Field maps locate codes and coefficients in packed records; the consumer's coordinate relations associate coefficients with groups and show which free and reduction coordinates must line up across lanes. On RISC-V these relations define two realizations of one snapshot. The \emph{encoded-field} grouped MAC realization of Figure~\ref{fig:layout} uses mixed-sign widening operations and arranges corresponding record bytes across outputs, so successive MAC steps read the same field from several outputs. When Equation~\eqref{eq:exact-width} holds and only a widening reduction uses the result, a \emph{decoded-wide} realization can instead keep records contiguous, copy full byte vectors, decode numerical operands near their uses and apply a wide dot. The first invests more in preparation for reuse; the second prepares less and does more work at each consumption.

Preparation scope supplies the quantity that compares them. Let $u$ be the extent, within the snapshot's owning region, of a consumer axis absent from that snapshot: the rows sharing one prepared record in the projection. Let $P_e,P_d$ estimate preparation work for the encoded-field and decoded-wide paths, and $W_e,W_d$ their work per consumer. For legal paths, decoded-wide execution is selected if
\begin{equation}
P_d+uW_d < P_e+uW_e.
\label{eq:construction-choice}
\end{equation}
This comparison leaves both paths' numerical requirements intact. Estimates use field positions, logical extents, group size and target vector capacity to count record-byte transfers, vector groups and consuming arithmetic. A known $u$ selects during compilation; a runtime extent produces a guard before the owning loop, with complete preparation and computation in each branch. Both preserve source reads, coefficients, updates and stores. One snapshot definition thus supports low-preparation single-row execution and preparation amortized across many rows.

The third case is state, where the way a value is observed decides when its complete form is needed. A subgroup traversal adds each weighted coefficient-group sum to an integer accumulator. If the loop state feeds only its update and nothing else observes it before the exit, vector lanes can accumulate separately and combine there, a realization we call \emph{deferred reduction}. Each lane adds its share of every update with wraparound at the state width, after the declared narrow wraps and widening. One lane receives the initializer, so the lane sum equals the source state after every update, including after zero iterations, and inactive terms contribute zero. Floating-point updates and operations with no-wrap assumptions do not use this realization. The lane sum supplies the representation map in Theorem~\ref{lem:partition}, and Appendix~\ref{app:semantics-preservation} gives the derivation. A resource check weighs the saved reductions against the additional live lane states; on x86, applying the transformation after dot selection retains the chosen instruction while moving horizontal reduction to the loop exit. Whole-block weighting already reduces each record once and has no per-coefficient-group integer state to defer.

Persistence trades work against registers, and the source's uses guide the choice. Retaining a decoded fragment saves work at later uses and occupies registers between them; a larger output slice shares more inputs and needs more accumulators. The compiler removes intermediate transfers when field consumers show a value is private, and keeps a matrix accumulator in its native representation until a use needs another form; integer and floating-point updates retain their respective source permissions. Appendix~\ref{app:implementation} gives the target-specific realization and resource checks, and Appendix~\ref{app:prefetch} describes the supplementary stream-prefetch rule.

These cases show why the author's controls reach the machine. Changing a partial type changes whether Equation~\eqref{eq:exact-width} holds; moving a preparation changes its owning region and the extent $u$ that repays it; reading an integer state inside a loop keeps a reduction that an exit-only state can defer. Each such edit produces a different Canonical program, and the compiler rebuilds supply, layout, instructions and physical state from it. Section~\ref{sec:eval-compiler} compares both operand realizations and the default choice with source and Canonical IR fixed.

\evaluationfloats
\section{Evaluation}
\label{sec:eval}
The evaluation answers three questions. Are \weft{} kernels fast (Section~\ref{sec:eval-perf})? We compare complete kernels with production libraries and measure them inside llama.cpp. Is the programming model useful (Section~\ref{sec:eval-model})? We write the same kernel in five approaches, change one decision at a time and count what a new format costs. Is the compiler useful (Section~\ref{sec:eval-compiler})? We fix the source and measure the realizations the compiler selects.

\subsection{Experimental Setup}
\label{sec:eval-setup}
Table~\ref{tab:platforms} lists the targets, which together cover 128- to 1024-bit vectors and three matrix facilities. SG2044 is a 64-core RISC-V server processor with 128-bit RVV. K1 and K3 are SpacemiT RISC-V processors whose X60 and A100 cores add the IME and IME2 matrix extensions to RVV. The x86 target is a Xeon Platinum 8470Q with 512-bit AVX-512 vectors, VNNI dot products and AMX matrix operations. Main operator comparisons use one pinned thread (Appendix~\ref{app:validation}). Applications use 64 threads on SG2044 and eight on the other targets, identically within each pair.

\begin{table}[!t]
\caption{Targets and main operator/application thread counts. The thread-scaling study additionally uses 1, 2, 4 and 8 threads.}
\label{tab:platforms}
\centering\small\setlength{\tabcolsep}{5pt}
\begin{tabular}{@{}llrcr@{}}\toprule
CPU target & Vector facilities & Bits & Matrix facilities & Threads (op./app.)\\\midrule
SG2044 & RVV & 128 & --- & 1 / 64\\
K1 / SpacemiT X60 & RVV & 256 & IME & 1 / 8\\
K3 / SpacemiT A100 & RVV & 1024 & IME2 & 1 / 8\\
Xeon Platinum 8470Q & AVX-512, VNNI & 512 & AMX & 1 / 8\\
\bottomrule\end{tabular}
\end{table}

The suite contains 553 operator--platform cases spanning encoded arithmetic, format conversion, complete projections, dense multiplication, normalization, softmax, positional embedding and attention; \OverallMatched{} have matched library timing references. Complete projections compute $Y=XW^\top$ from floating-point activations and stored weights, including activation preparation. Their main-suite shape is $N=K=4096$, with $M=1$ for decode and $M=128$ for prefill. Microkernels start from packed operands. Each comparison fixes its shape, type and input seed, and controlled studies that vary one source or compiler decision state their own shapes. Appendix~\ref{app:measurement} details the workloads and validation coverage.

GGML~\cite{ggml2026llamacpp} provides the principal production references through native vector routines and complete graph calls, using its optimized RVV, VNNI and matrix paths. x86 quantized projections use GGML's default AMX weight storage: persistent weight preparation is outside timing, while activation preparation is inside. oneDNN supplies bfloat16 (BF16) and 8-bit integer (INT8) references; complete single-precision general matrix multiplication (FP32 GEMM) also compares oneDNN 3.13.4 and OpenBLAS 0.3.34.

Eight model--platform deployments use llama.cpp. SG2044 and K1 run Llama~2 7B in Q4\_0, GGML's 4-bit format with one scale per 32 weights, and DeepSeek 8B in Q4\_K\_M, which mixes Q4\_K and Q6\_K tensors; x86 also runs Qwen~2.5 14B in Q4\_K\_M. K3 runs DeepSeek against the vendor IME2 backend, with a separate CPU-vector backend comparison. SG2044, K1 and x86 measure 128-token prefill and 32-token decode after a 512-token context. The K3 deployment uses a short-context workload: 32-token prefill and eight-token decode after 32 tokens. Each pair fixes inputs, threads, weight policy and half-precision key/value caches.

Correctness precedes timing. Quantization checks every stored byte exactly; complete projections and FP32 GEMM check every output. General floating-point outputs must be finite and satisfy $|y-\hat y|\le10^{-4}+2\times10^{-3}|\hat y|$, and attention and Welford use independent higher-precision references. Application validation compares complete vocabulary logits at the final prefill and two teacher-forced decode positions. Appendix~\ref{app:measurement} gives the full contracts, finite-width checks and differential tests.

Native operator timing includes preparation and execution of the grid, the collection of independent kernel instances, and excludes compilation and Python dispatch. Appendix~\ref{app:validation} gives the warmup and batching protocol. Speedups divide paired reference and \weft{} process medians, with geometric aggregation across processes and cases. Tuning ends before formal timing; selected bindings are fixed and checked as above.

Each application process measures five complete stage times per implementation; process ratios divide the reference median by the \weft{} median, and independent processes are aggregated geometrically. x86 deployments use two processes; Appendix~\ref{app:measurement} lists the others. Main timing is uninstrumented; separate diagnostic windows trace actual nodes across workers and use clipped wall-clock interval unions to measure stage coverage.

\subsection{Overall Performance}
\label{sec:eval-perf}
\begin{figure}[!t]\centering
\begin{subfigure}[t]{.557\linewidth}\includegraphics[width=\linewidth]{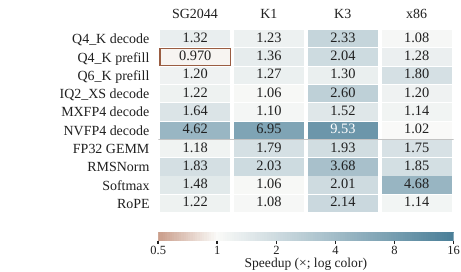}\caption{Representative computation roles.}\end{subfigure}\hfill
\begin{subfigure}[t]{.429\linewidth}\includegraphics[width=\linewidth]{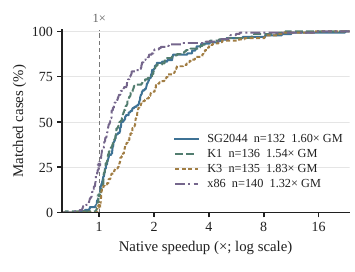}\caption{All matched cases.}\end{subfigure}
\caption{Native operator performance relative to optimized library references. (a) Representative kernels; color is logarithmic in reference/\weft{} latency and 1$\times$ is neutral. (b) Distributions over all \OverallMatched{} comparisons; legends give case counts and geometric means.}
\label{fig:kernels}\Description{A ten-by-four heatmap presents representative operators, alongside cumulative distributions of the complete matched set for each target.}\end{figure}

Across encoded arithmetic, format conversion, dense computation and row kernels such as normalization and softmax, \weft{} achieves geometric-mean speedups of \OverallGMSg{}$\times$ on SG2044, \OverallGMKOne{}$\times$ on K1, \OverallGMKThree{}$\times$ on K3 and \OverallGMX{}$\times$ on x86 over optimized library references, and it is faster in \OverallFaster{} of the \OverallMatched{} matched comparisons (Figure~\ref{fig:kernels}).

These gains come from extending efficient execution to new formats, organizing the work within a kernel, and constructing vector or matrix instructions for that work. Field definitions bring a format to a target without a new hand-written kernel; preparation and state scopes let authors reduce repeated work; the compiler turns the chosen organization into machine operations. Sections~\ref{sec:eval-model} and~\ref{sec:eval-compiler} examine these contributions separately.

Complete Q4\_K decode/prefill and Q6\_K prefill span \OverallProjectionMin{}--\OverallProjectionMax{}$\times$ across the measured targets, with activation quantization and the complete projection inside each call. On x86, GGML's default Q4\_K path stores weights in its AMX layout and quantizes activations with \code{quantize\_row\_q8\_K\_ref}. NVFP4 shows how field definitions extend efficient execution to a new floating-point format. Complete decode reaches \OverallNvRvvMin{}--\OverallNvRvvMax{}$\times$ on the RISC-V targets and \OverallXNvDecode{}$\times$ on x86, and complete prefill reaches \OverallMaximum{}$\times$ on SG2044 at $M=128$, $N=K=4096$, the largest ratio in the matched set. The evaluated RISC-V GGML builds dispatch NVFP4 dot products to their generic C implementation, while \weft{} compiles the format's field operations and their consumers through its vector path, supplying the native execution that the new format needs.

Row kernels show how organization changes the work that reaches the machine. The x86 softmax and root-mean-square normalization (RMSNorm) cases reach \OverallXSoftmax{}$\times$ and \OverallXRms{}$\times$, respectively. In the \weft{} softmax, the maximum, exponential values, sum and normalization form one row-local value chain, so the lowered IR loads the row once and stores only the final result. GGML evaluates the exponential with vector code, while its general softmax path copies and scales a temporary row and then rescales the output. The RMSNorm comparison with GGML's fused normalization--weight entry combines an author choice with compilation: the program accumulates the square sum in FP32, whereas GGML accumulates it in double precision. Table~\ref{tab:rms-precision} separates the numerical choice from the compiled performance at matching accumulation stages.

\begin{figure}[!t]\centering
\begin{subfigure}[t]{.486\linewidth}\includegraphics[width=\linewidth]{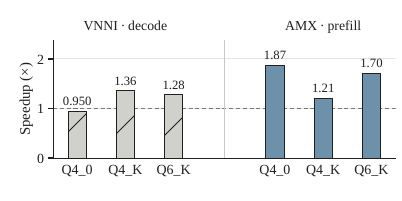}\caption{x86 prequantized tiles.}\end{subfigure}\hfill
\begin{subfigure}[t]{.493\linewidth}\includegraphics[width=\linewidth]{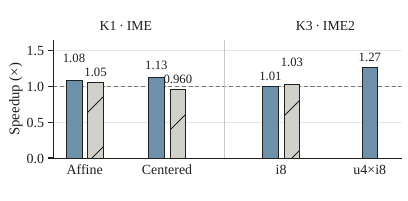}\caption{RISC-V packed microkernels.}\end{subfigure}
\caption{Vector and matrix microkernels against their native references. Blue denotes prefill and hatched gray decode. x86 decode uses VNNI and prefill uses AMX; the RISC-V cases use packed IME/IME2 operands. Each ratio compares the same native workload on one CPU. Dashed lines mark parity.}
\label{fig:hardware}\Description{Narrow bars compare six x86 microkernels and the K1 IME and K3 IME2 microkernels with their native references.}\end{figure}

Figure~\ref{fig:hardware} isolates instruction construction by measuring vector and matrix microkernels on prepared operands. The x86 cases reach \OverallXHardwareMin{}--\OverallXHardwareMax{}$\times$ against matching GGML routines, and the K1 IME and K3 IME2 cases reach \OverallKOneHardwareMin{}--\OverallKOneHardwareMax{}$\times$ and \OverallKThreeHardwareMin{}--\OverallKThreeHardwareMax{}$\times$, respectively, through constructed VNNI, AMX, IME and IME2 computation. These generated sequences stay close to or outperform the hand-written routines even without preparation gains. Q4\_0 VNNI compares native vector-dot routines; applications use GGML's backend for persistently packed weights at their actual layer shapes.

\begin{figure}[!t]\centering
\includegraphics[width=.65\linewidth]{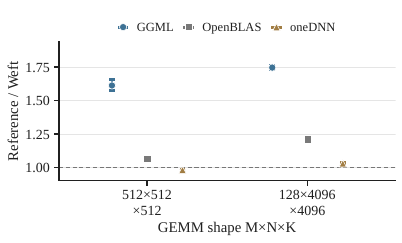}
\caption{Single-thread FP32 GEMM on Xeon 8470Q, including per-call packing. Markers give the geometric mean of reference/Weft latency ratios from two independent processes; segments show their range.}
\label{fig:fp32-libraries}\Description{The main projection-sized GEMM and a cubic GEMM are compared to three optimized CPU libraries using paired latency ratios.}\end{figure}

Figure~\ref{fig:fp32-libraries} compares complete FP32 GEMM at $128\times4096\times4096$ and $512^3$ on one Xeon 8470Q thread. The shape-specialized \weft{} program packs activations into contiguous row blocks, reuses each weight panel across those blocks and keeps an $8\times32$ state across the full reduction. Each inner iteration performs four ordered updates, and packing remains inside the timed call. This organization and its compiled execution bring a general kernel language to oneDNN's performance on both shapes, ahead of GGML and OpenBLAS: \weft{} achieves \OverallFpGgmlMin{}--\OverallFpGgmlMax{}$\times$ over GGML, \OverallFpOpenblasMin{}--\OverallFpOpenblasMax{}$\times$ over OpenBLAS and \OverallFpOnednnMin{}--\OverallFpOnednnMax{}$\times$ relative to oneDNN.

\begin{figure}[!t]\centering
\begin{subfigure}[t]{.325\linewidth}\includegraphics[width=\linewidth]{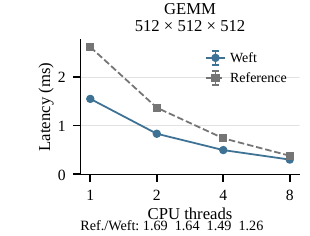}\caption{Dense multiplication.}\end{subfigure}\hfill
\begin{subfigure}[t]{.325\linewidth}\includegraphics[width=\linewidth]{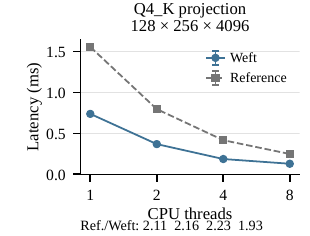}\caption{Complete projection.}\end{subfigure}\hfill
\begin{subfigure}[t]{.325\linewidth}\includegraphics[width=\linewidth]{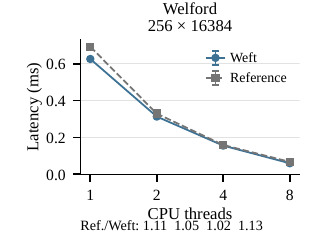}\caption{Streaming statistics.}\end{subfigure}
\caption{Complete execution on 1, 2, 4 and 8 Xeon 8470Q cores. Curves report absolute latency; the bottom ratios compare the reference with Weft in the same thread-count order. The references are GGML for GEMM/projection and blocked C/OpenMP for Welford. Markers give means of independent process medians and error bars show their range.}
\label{fig:thread-execution}\Description{Three independent latency plots compare Weft and matched native references as thread counts increase.}\end{figure}

A CPU grid distributes independent output regions among threads. Figure~\ref{fig:thread-execution} measures complete GEMM, Q4\_K projection and Welford calls through the shared native executor on Xeon 8470Q. GEMM divides rows among programs, each calling the same panel procedure as Figure~\ref{fig:fp32-libraries} with local activation and weight workspaces and packing its inputs within the timed call. Q4\_K prepares activations once per invocation, then the output tasks consume these records and persistent packed weights. Increasing from one to eight threads improves the three workloads by \ThreadGemmScaling{}$\times$, \ThreadProjectionScaling{}$\times$ and \ThreadWelfordScaling{}$\times$, respectively. At eight threads, their matched speedups are \ThreadGemmEightRatio{}$\times$, \ThreadProjectionEightRatio{}$\times$ and \ThreadWelfordEightRatio{}$\times$.

Welford's superlinear scaling follows a cache-capacity effect: L2 cache demand misses fall from about 140 million to 35--36 million as the 16\,MiB input spreads across the cores' private caches.

The generated computations also run within GGML's existing graph and worker team, using its persistent weight layout and output partition. With common activation preparation, replacing the Q4\_K computation gives \IntegratedQFourDecodeMin{}--\IntegratedQFourDecodeMax{}$\times$ across 1--8 threads at $M=1,N=256,K=4096$; this short traversal leaves its loads to hardware streaming. Single-thread prefill with $M=128$ separates the two generated parts. GGML's call takes \QFourBoundaryNativeMs{}\,ms. The compiled \weft{} quantizer produces identical Q8\_K bytes and lowers the call to \QFourBoundaryPreparedMs{}\,ms with GGML's computation. Replacing the computation as well gives \QFourBoundaryComputeMs{}\,ms, a \QFourBoundaryFullPrefillSpeed{}$\times$ improvement, and the standalone grid running the same computation takes \QFourBoundaryGridMs{}\,ms. Appendix~\ref{app:measurement} holds the common preparation fixed across worker counts.

\begin{figure}[!t]\centering
\includegraphics[width=\linewidth]{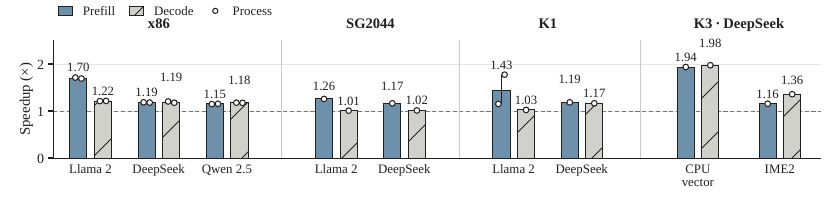}
\caption{End-to-end llama.cpp speedup. Blue denotes prefill and hatched gray decode. Each process records five complete stage times per implementation; bars give the geometric mean of per-process median ratios, and points with ranges show independent processes where a deployment has more than one. Model and execution settings match within each pair. K3's CPU-vector and vendor IME2 configurations use their respective native references; the eight-deployment geometric means and maxima count K3 once, using IME2.}
\label{fig:e2e}\Description{Paired narrow bars show prefill and decode for Llama 2, DeepSeek and Qwen 2.5, grouped by CPU and the two K3 backend policies.}\end{figure}

In llama.cpp, the \OverallModelCount{} model--platform deployments achieve geometric-mean speedups of \OverallAppPrefillGM{}$\times$ for prefill and \OverallAppDecodeGM{}$\times$ for decode (Figure~\ref{fig:e2e}). Across the three x86 models, prefill reaches \OverallAppXPrefillMin{}--\OverallAppXPrefillMax{}$\times$ and decode reaches \OverallAppXDecodeMin{}--\OverallAppXDecodeMax{}$\times$. SG2044 achieves \OverallAppSgPrefillMin{}--\OverallAppSgPrefillMax{}$\times$ for prefill and \OverallAppSgDecodeMin{}--\OverallAppSgDecodeMax{}$\times$ for decode; K1 achieves \OverallAppKOnePrefillMin{}--\OverallAppKOnePrefillMax{}$\times$ and \OverallAppKOneDecodeMin{}--\OverallAppKOneDecodeMax{}$\times$, respectively. On K3, the vendor IME2 comparison gives \OverallAppKThreePrefillMin{}$\times$ for prefill and \OverallAppKThreeDecodeMin{}$\times$ for decode. The deployment means and maxima count K3 once through that native matrix backend, and the figure shows its CPU-vector configuration separately as a second backend comparison on the same machine. Each measurement includes graph execution, activation processing and thread scheduling.

The generated computations enter these deployments as graph nodes. On x86, decode uses VNNI within GGML's packed-weight backend: DeepSeek and Qwen replace Q4\_K and Q6\_K entries, and Llama~2 replaces Q4\_0 while retaining its native Q6\_K output head. Layer output widths span 1,024--14,336, and output heads reach 152,064. Each generated entry consumes packed weights and shared prepared activations within the worker's output partition. The replaced matrix nodes occupy \VEighteenDecodeCoverageMin{}--\VEighteenDecodeCoverageMax{}\% of native decode time, measured from the wall-clock union of worker intervals in separate diagnostic runs. Without instrumentation, replacing only computation speeds up the complete decode stage by \VEighteenAppDecodeComputeMin{}--\VEighteenAppDecodeComputeMax{}$\times$, replacing only quantization gives \VEighteenAppDecodeQuantizerMin{}--\VEighteenAppDecodeQuantizerMax{}$\times$, and replacing both gives \VEighteenAppDecodeFullMin{}--\VEighteenAppDecodeFullMax{}$\times$. Appendix~\ref{app:measurement} connects node shapes and roles to these complete-stage results.

These kernels carry operator gains into complete application stages. On x86, matrix computation occupies most native decode time and its replacement yields nearly all of the stage speedup; changing activation quantization alone contributes little. Generated kernels thus fit an existing graph, weight layout and worker team. We next examine how authors organize their work and how the compiler realizes it.

\subsection{Effect of the Programming Model}
\label{sec:eval-model}
\begin{figure}[!t]
\centering
\captionsetup[subfigure]{skip=2pt}
\begin{subfigure}[t]{\linewidth}
\centering\includegraphics[width=\linewidth]{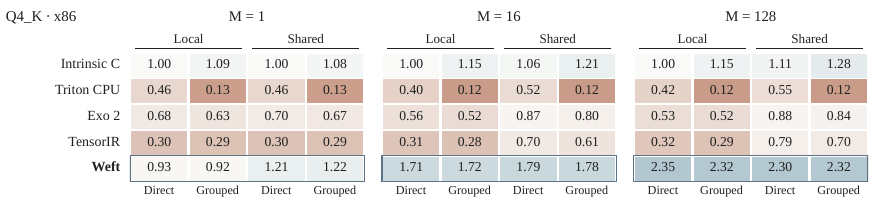}
\caption{Q4\_K controls on x86.}
\end{subfigure}
\vspace{1mm}
\begin{subfigure}[t]{\linewidth}
\centering\includegraphics[width=\linewidth]{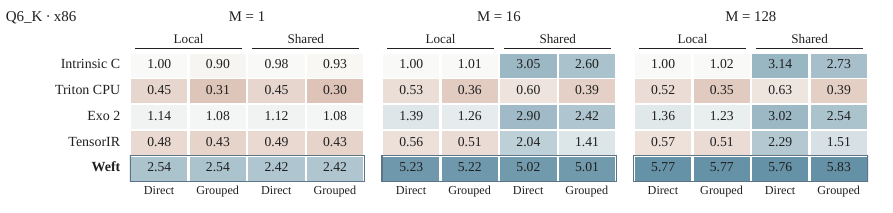}
\caption{Q6\_K controls on x86.}
\end{subfigure}
\includegraphics[width=\linewidth]{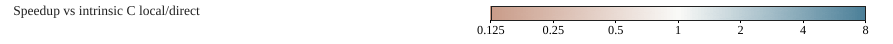}
\caption{Five approaches implementing the same author decisions. Ratios use intrinsic C local/direct at each shape as the reference. All programs compute the complete projection, including activation quantization, at $N=256$, $K=4096$.}
\label{fig:control-performance}
\Description{Q4 and Q6 performance heatmaps compare five programming approaches over four control combinations and three workload sizes using one common reference per shape.}
\end{figure}

\noindent\textbf{Five approaches.} We begin by giving five approaches the same decisions. Figure~\ref{fig:control-performance} compares Q4\_K and Q6\_K projections written in \weft{}, intrinsic C, Triton CPU, Exo~2 and TensorIR~\cite{triton2026cpu,ikarashi2025exo2,feng2023tensorir}. Each approach implements local or shared preparation crossed with direct or grouped accumulation, at $M=1,16,128$, $N=256$ and $K=4096$, and each call includes activation quantization and the full projection. The approaches differ in where those decisions are written (Table~\ref{tab:interfaces}): as instruction sequences and buffers in intrinsic C, as schedules and instruction bindings over an arithmetic definition in Exo and TensorIR, as operations over logical tensor blocks in Triton CPU, and as encoding, typed-group, stage and state definitions in \weft{}, from which the compiler constructs operand supply, layouts and instructions. Comparing the fastest complete configuration of each approach at each shape, \weft{} is \VEighteenCMin{}--\VEighteenCMax{}$\times$ faster than intrinsic C, \VEighteenExoMin{}--\VEighteenExoMax{}$\times$ faster than Exo, \VEighteenTensorIRMin{}--\VEighteenTensorIRMax{}$\times$ faster than TensorIR and \VEighteenTritonMin{}--\VEighteenTritonMax{}$\times$ faster than Triton CPU.

For direct Q6\_K at $M=1$, intrinsic C and \weft{} share whole-block weighting and retained output, but construct operands differently. C calls a vectorized decoder for each weight record, storing decoded bytes and coefficients in a temporary that its dot loop reloads. \weft{} feeds encoded fields through vector operations directly into dots, without that decoder call or complete decoded-record temporary. Its generated 512-bit dots reuse activations across several outputs; C's selected binding uses 128-bit dots for one output. Field-directed operand construction thus combines wider arithmetic with cross-output reuse. All five implementations include their author-written helpers, schedules and bindings, share inputs, numerical requirements and timing, and use a binding selected over the four configurations before measurement (Appendix~\ref{app:source-edits}).

Within \weft{}, each decision can be changed at its own definition: \code{prepare} defines the fields and their stage, \code{calculate} selects the typed partial, and the traversal passes the tuple between them. We change one decision at a time, in the order of Table~\ref{tab:syntax}.

\noindent\textbf{Field interpretation.} A new format changes field interpretation and reuses the rest. The Python factory of Section~\ref{sec:model} binds the format once for this complete program. Adding a format then shows which work an author does not repeat. The first Q4\_K implementation contains \VNInitialTokens{} tokens, including the factory, typed entry, traversals and field helpers. Adding Q6\_K adds \VNFormatTokens{} tokens for its field helper and one factory instance. Activation quantization, both traversals and the weighted-partial computation carry over, and the compiler constructs instructions for the new fields, including Q6\_K's bias correction for unsigned-by-signed dot instructions, through its existing mechanisms. Table~\ref{tab:format-addition} compares the same construction and addition tasks across five approaches. The format increment is \VNFormatSavingsMin{}--\VNFormatSavingsMax{}\% smaller than in the other implementations.

\begin{table}[!t]\centering\small
\caption{Projection construction and extension using existing libraries: initial Q4\_K and Q6\_K addition, in tokens. Counts include author helpers, factories, entries, schedules and instruction specifications, including embedded code. Files counts changed files. Fixed library dependencies, including Weft's Encodings and activation quantizer, are listed in Appendix~\ref{app:source-edits}.}
\label{tab:format-addition}
\begin{tabular}{@{}lrrr@{}}\toprule Approach & Initial Q4\_K & Files & Q6\_K addition\\\midrule
\VNIncrementRows
\bottomrule\end{tabular}\end{table}

Shared definitions supply most of the computational code used across the kernel library. Charging each of the \WMPrograms{} author programs for all its computational dependencies gives \WMChargedSLOC{} source lines of code (SLOC); counting each shared definition once gives \WMUniqueSLOC{}, a reuse factor of \WMReuseFactor{}. Nearly two thirds of the helpers, \WMSharedHelpers{} of \WMHelperDefinitions{}, serve at least two programs and \WMHelpersAcrossTargets{} serve several targets; more than half of the Encodings, \WMEncodingsAcrossFamilies{} of \WMEncodings{}, serve several operator families. Table~\ref{tab:model-source} compares the source of matched interfaces with C. Complete projections reuse these components and add the scopes connecting preparation to output state.

\begin{table}[!t]
\caption{Source required for matching interfaces. Ratios are median \weft{}/C SLOC per comparison. Computational SLOC includes recursively referenced helpers; the next column also includes format declarations and local tables. ``Shorter'' uses that complete count. Comments and Python docstrings are excluded.}
\label{tab:model-source}
\centering\small\setlength{\tabcolsep}{5pt}
\begin{tabular}{@{}lrrrr@{}}
\toprule Interface & Comparisons & Computation & With formats & Shorter\\\midrule
\WMSourceRowsEN
\bottomrule
\end{tabular}
\end{table}

\begin{figure}[!t]
\centering\includegraphics[width=.82\linewidth]{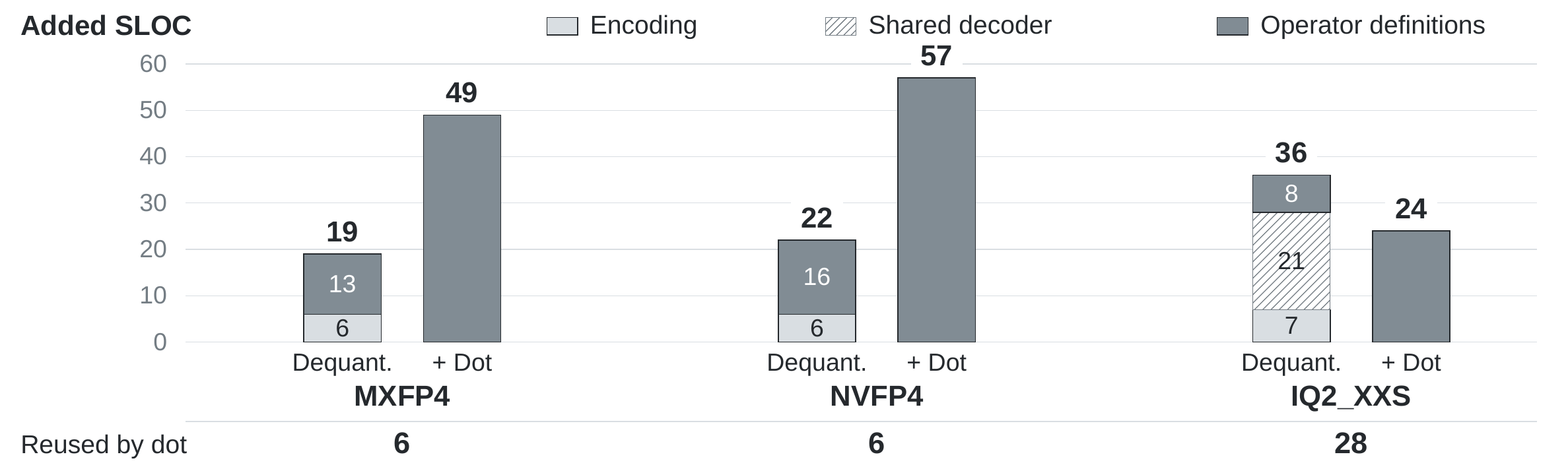}
\caption{Incremental source for a format and its second operator. Dequantization introduces the Encoding, shared decoder and first operator; the dot bars count additional definitions. The bottom row gives source introduced by dequantization and reused by dot. Total additions are 68, 79 and 60 SLOC. Compiler changes are accounted for separately in the text.}
\label{fig:increment-reuse}
\Description{Paired stacked bars separate first-operator source from second-operator additions for MXFP4, NVFP4 and IQ2 XXS. A row below gives reused source.}
\end{figure}

Figure~\ref{fig:increment-reuse} follows this reuse while adding formats and a second operator. Starting with existing language and library mechanisms, MXFP4 (a four-bit microscaling floating-point format), NVFP4 and IQ2\_XXS introduce \WMMXNewSLOC{}, \WMNVNewSLOC{} and \WMIQNewSLOC{} SLOC for dequantization and dot together. After dequantization, the dot adds \WMMXSecondSLOC{}, \WMNVSecondSLOC{} and \WMIQSecondSLOC{} SLOC, respectively. IQ2\_XXS shares \WMIQSharedSLOC{} newly introduced lines of Encoding and decoder between the two operators, and its consumers then choose their own arithmetic form. The same source definitions run on x86 and K1 with explicit numerical parameters. IQ2\_XXS uses grouped partials and multiple persistent accumulators on x86, while K1 selects direct accumulation and a sign-table path, and the Encoding, decoder and surrounding program are retained.

New formats build on existing compiler mechanisms and extend them for later programs. MXFP4 required no compiler change. NVFP4 added \WMNVCompilerAdded{} lines to materialize deferred fields in their original coordinates before reshape; IQ2\_XXS added \WMIQCompilerAdded{} and removed \WMIQCompilerRemoved{} lines in active-domain propagation and contiguous local-memory planning and verification. These general mechanisms serve later programs. Programs also carry across targets: \WMRVVOneProgram{} of \WMRVVCaseNames{} RVV workload names use one author program on all registered targets, and 43 of the remaining 47 change only their numerical or traversal organization while reusing the same Encoding, field helpers and compilation mechanisms.

\begin{figure}[!t]\centering
\begin{subfigure}[t]{.49\linewidth}\includegraphics[width=\linewidth]{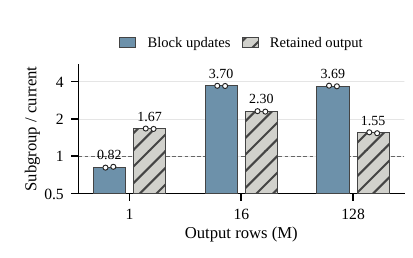}\caption{Q4\_K.}\end{subfigure}\hfill
\begin{subfigure}[t]{.49\linewidth}\includegraphics[width=\linewidth]{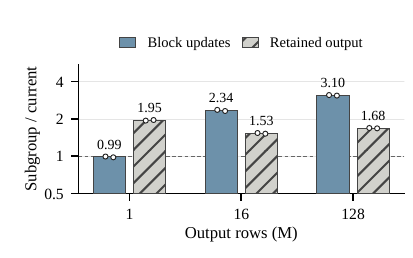}\caption{Q6\_K.}\end{subfigure}
\caption{Arithmetic form and state lifetime with the same compiler and physical bindings. Bars compare whole-block weighting with per-block output updates or retained output state against subgroup traversal. Each shape fixes row and column groups, shared preparation and four-product precision; complete calls include activation quantization. Bars are geometric means of two process ratios; markers show the individual ratios.}
\label{fig:source-organization}
\Description{Two compact plots compare complete projection times after changing arithmetic traversal and output-state scope at three row counts.}
\end{figure}

\noindent\textbf{Arithmetic form.} Figure~\ref{fig:source-organization} fixes the compiler, row and column binding, shared preparation and four-product width, and varies the arithmetic form and the state lifetime. All programs use the default pipeline, including deferred reduction wherever the coefficient-group state qualifies. With per-block output updates, whole-block weighting improves the four multirow tasks by \AuthorBlockGainMin{}--\AuthorBlockGainMax{}$\times$ over subgroup traversal: coefficients, integer partials and field coordinates stay in one vector expression, removing the per-element extraction and reconstruction of coefficient groups. The retained whole-block programs improve on subgroup traversal by \AuthorSingleGainMin{}--\AuthorSingleGainMax{}$\times$.

The partial type is free to follow the numerical method: a partial declared narrow runs on the same wide instructions. On x86, grouped/direct latency factors are \WMQFourWeftGroupCostMin{}--\WMQFourWeftGroupCostMax{} for Q4\_K and \WMQSixWeftGroupCostMin{}--\WMQSixWeftGroupCostMax{} for Q6\_K. Propagated field ranges prove the four-product groups exact, and for all six tasks and both preparation scopes, direct and grouped programs have identical executable instruction sections. On SG2044, grouped/direct latency ratios remain within \WMSGGroupingMin{}--\WMSGGroupingMax{} because the compiler realizes both widths through the same exact wide arithmetic. Groups that can overflow keep their declared narrow results, as defined in Section~\ref{sec:model-semantics}.

Accumulation type is also part of arithmetic form, and RMSNorm isolates it within one row program. Both variants square FP32 inputs; one accumulates these squares in FP32, while the other converts them to double precision (FP64), computes the sum and mean in FP64, and converts the mean back before the FP32 epsilon, reciprocal square root and output operations. The latter follows GGML's accumulation stages. At $128\times4096$, it is \RMSXDoubleSpeed{}$\times$ faster than GGML on x86 and \RMSKThreeDoubleSpeed{}$\times$ on K3. Choosing FP32 accumulation gives a further \RMSXChoiceGain{}$\times$ and \RMSKThreeChoiceGain{}$\times$ improvement, respectively, producing overall speedups of \RMSXFloatSpeed{}$\times$ and \RMSKThreeFloatSpeed{}$\times$. On x86, the generated code changes from \code{vcvtps2pd}/\code{vaddpd} to FP32 accumulation, while the input, weighting and output computation remain shared. Table~\ref{tab:rms-precision} separates the two effects.

\begin{table}[!t]\centering\small
\caption{RMSNorm accumulation choice and compiled performance. Times are means of the two process medians in $\mu$s. FP64 follows GGML's accumulation stages. The final columns report geometric means of matched process ratios.}
\label{tab:rms-precision}
\setlength{\tabcolsep}{4pt}
\begin{tabular}{@{}llrrrrr@{}}\toprule
CPU & Shape & GGML & Weft FP64 & Weft FP32 & GGML/FP64 & FP64/FP32\\\midrule
\RMSPrecisionRows
\bottomrule\end{tabular}
\end{table}

\begin{figure}[!t]\centering
\includegraphics[width=\linewidth]{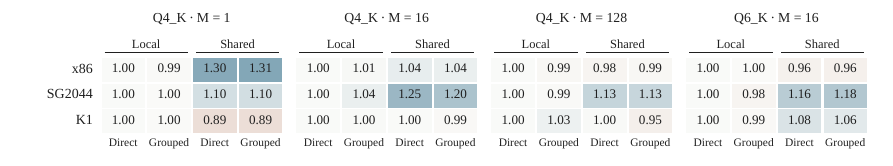}
\includegraphics[width=\linewidth]{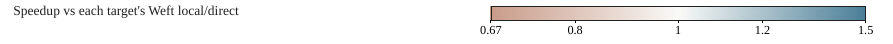}
\caption{Preparation scope and partial type across CPU targets. Each row uses its own \weft{} local/direct program as the reference. The four columns select local/shared preparation and direct/grouped accumulation.}
\label{fig:weft-controls}
\Description{Per-target speedups isolate changes in preparation scope and typed grouping within the Weft model.}
\end{figure}

\noindent\textbf{Preparation scope.} Preparation scope changes how the compiler supplies prepared fields; the Encoding, helpers and calculation stay fixed. Shared preparation gains \WMSGSharingMin{}--\WMSGSharingMax{}$\times$ on SG2044 and \WMKOneSharedQSix{}$\times$ for direct Q6\_K at $M=16$ on K1, where multiple rows reuse prepared fields (Figure~\ref{fig:weft-controls}). For a single row, target code determines the benefit. On x86, staging improves Q4\_K by \VEighteenQFourSharing{}$\times$: local code rebuilds vectors from extracted field bytes, whereas staging supplies vector field fragments to that row's consumers. On K1, both variants already decode fields as vectors, and decoding is hoisted from the row loop even in local code. Staging removes no comparable reconstruction: its widening multiplies and reductions reuse one product temporary, while local code interleaves independent chains and improves by \WMKOneLocalQFour{}$\times$. Preparation scope therefore affects both reuse across consumers and the physical realization serving each one.

\noindent\textbf{State lifetime.} State lifetime decides how long an output accumulator is retained. In single-row execution, retaining the accumulator as level state across 16 input blocks gives one final store and improves on per-block updates by \AuthorQFourRetained{}$\times$ for Q4\_K and \AuthorQSixRetained{}$\times$ for Q6\_K. For Q4\_K, the retained and per-block executions retire 40.0 and 64.8 million instructions per 128 calls, respectively. Multirow tasks move the other way, favoring per-block updates over a larger retained output state by \AuthorMultiUpdateMin{}--\AuthorMultiUpdateMax{}$\times$.

\begin{table}[!t]
\caption{Sequential and blocked state updates on x86. Latencies are in $\mu$s. Seq. and Block denote sequential and blocked \weft{} programs. References are vectorized blocked C for Welford and a complete C/OpenBLAS attention implementation. Shapes are $M\times N$ and $T_q\times T_k$, with attention dimension $D=64$. Bindings specify row and block sizes and the query and key group sizes.}
\label{tab:model-state}
\centering\small\setlength{\tabcolsep}{4pt}
\begin{tabular}{@{}llcrrrr@{}}
\toprule Task & Shape & Binding & Seq. & Block & Ref. & Seq./Block\\\midrule
\WMStateRowsEN
\bottomrule
\end{tabular}
\end{table}

Stateful algorithms exercise the same control beyond packed arithmetic (Table~\ref{tab:model-state}). In blocked Welford, local reductions construct a summary of each block, and a helper merges that summary into the persistent count, mean and second moment; the appendix gives this merge as Equation~\eqref{eq:model-welford}. With one row and a 256-element block fixed for every shape, the organization replaces a long element-by-element dependence chain with fewer state merges and improves latency by \WMWelfordStateGainMin{}--\WMWelfordStateGainMax{}$\times$, and the resulting programs outperform vectorized blocked C by \WMWelfordReferenceGainMin{}--\WMWelfordReferenceGainMax{}$\times$. Blocked attention (Equation~\eqref{eq:model-attention}) preserves the coupled maximum, denominator and output recurrence while computing key-block contributions together. With 16 keys per block and a fixed query-group choice for each workload class, it improves on the sequential \weft{} program by \WMAttentionStateGainMin{}--\WMAttentionStateGainMax{}$\times$. Its complete reference uses two OpenBLAS SGEMMs for the score and output products, with C code for masking, softmax and intermediate storage, and the blocked \weft{} program is \WMAttentionReferenceGainMin{}--\WMAttentionReferenceGainMax{}$\times$ faster than that complete computation.

Author decisions thus determine the work a program asks for: what a new format must define, whether arithmetic proceeds by whole input blocks or coefficient groups and in what precision it accumulates, which consumers share a preparation, and how long an output or a dependence chain stays in state. Separate definitions let an author revise one decision while the rest of the program, and the work already done for earlier formats, stays in place.

\subsection{Effect of the Compiler}
\label{sec:eval-compiler}
\begin{figure}[!t]\centering
\begin{subfigure}[t]{.49\linewidth}\centering
\includegraphics[width=\linewidth]{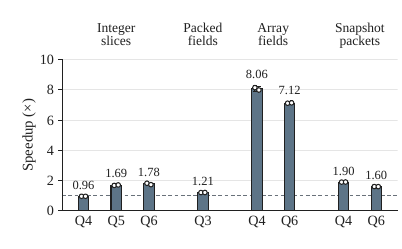}
\caption{Encoding and consumption on x86.}
\end{subfigure}\hfill
\begin{subfigure}[t]{.49\linewidth}\centering
\includegraphics[width=\linewidth]{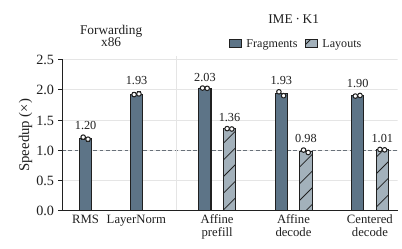}
\caption{Value forwarding and matrix state.}
\end{subfigure}
\caption{Physical mechanisms under unchanged source semantics. Bars give the geometric mean of disabled/full latency ratios across two processes; dots show each process's ratio and whiskers its paired-batch interquartile range. Field maps enable direct decoding of saved arrays; value and state uses enable forwarding and fragment retention.}
\label{fig:compiler-ablation}
\Description{Two measured panels isolate encoding, consumption, forwarding and matrix-state mechanisms with unchanged Canonical IR.}
\end{figure}

\begin{figure}[!t]\centering
\begin{subfigure}[t]{.49\linewidth}\centering
\includegraphics[width=\linewidth]{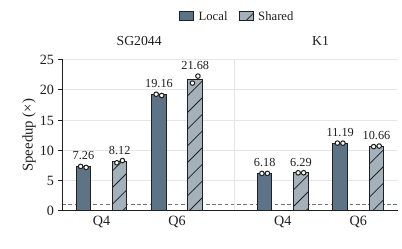}
\caption{Range-guided wide execution on RISC-V.}
\end{subfigure}\hfill
\begin{subfigure}[t]{.49\linewidth}\centering
\includegraphics[width=\linewidth]{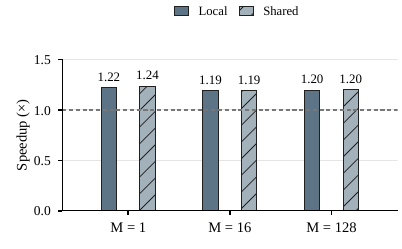}
\caption{x86 source-range propagation.}
\end{subfigure}
\caption{Source bounds retained through compilation. Both panels fix the source and Canonical program; bars give geometric means of two process ratios (disabled/enabled). (a) Q4/Q6, $M=16$, compares wide execution with general grouped computation; dots show process ratios and whiskers paired-batch interquartile ranges. (b) Q6, $M=1,16,128$, compares source-range propagation with range recovery after instruction selection. All use $N=256,K=4096$.}
\label{fig:range-performance}\label{fig:source-ranges}
\Description{Separate RISC-V and x86 panels measure how source range facts enable efficient implementations of finite-width arithmetic.}
\end{figure}

We now hold the program fixed and measure what the compiler does with each decision, in the order of Table~\ref{tab:syntax}. Each study keeps the source, the Canonical program, inputs, target options and numerical checks fixed and disables or replaces one mechanism. Figure~\ref{fig:compiler-ablation} measures field, value and state mechanisms, Figure~\ref{fig:range-performance} the use of numerical ranges, and Tables~\ref{tab:construction-choice} and~\ref{tab:deferred-reduction} the selection of operand supply and state representation.

\noindent\textbf{Field interpretation.} Encoding information changes how stored records reach arithmetic. In the staged dequantizers, a level saves encoded records before their row and field consumers execute. Encoded-array lowering uses the declared field map to decode vector fragments directly from this saved representation, instead of extracting each field element separately. The Q4\_K physical program uses \EncodedScalarLoadsAfter{} scalar \code{llvm.load} operations instead of \EncodedScalarLoadsBefore{}, with vector field accesses preserving the same source read. The mechanism improves the Q4\_K and Q6\_K programs by \EncodedQFour{}$\times$ and \EncodedQSix{}$\times$. Three further mechanisms carry packed data efficiently to its consumers. Snapshot packets move saved records in vectors, giving \PacketsQFour{}$\times$ and \PacketsQSix{}$\times$. Integer slicing computes only the smaller vectors consumers require, improving Q5\_K (GGML's five-bit weight format) and Q6\_K dots by \IntegerQFive{}$\times$ and \IntegerQSix{}$\times$. Sub-byte projection replaces narrow-field permutations with native integer-vector operations, improving Q3\_K (GGML's three-bit weight format) by \PackedQThree{}$\times$.

\noindent\textbf{Arithmetic form.} Numerical-range information turns grouped source arithmetic into efficient RISC-V dot execution. In the matched projection, decoded weight and activation values enter the four-product \code{i16} operation as numerical operands, and a widened reduction consumes its result. Their declared field types bound the operands, allowing the compiler to prove that each partial fits \code{i16} and implement the closed chain as an \code{i32} dot. Disabling the proof leaves the general grouped projections, finite-width arithmetic and subsequent reduction. At $M=16$, $N=256$, $K=4096$, the proof improves Q4\_K by \RangeQFourSG{}$\times$ on SG2044 and \RangeQFourKOne{}$\times$ on K1, and Q6\_K by \RangeQSixSG{}$\times$ and \RangeQSixKOne{}$\times$, respectively, across the two preparation scopes.

Carrying the same source bounds through x86 lowering removes redundant work after instruction selection (Figure~\ref{fig:source-ranges}). The intervention holds each grouped Q6\_K source and Canonical program fixed, and compares the source-derived proof with range recovery from the selected operations. With range recovery, generated code retains 64 truncation/sign-extension pairs after biased dot selection at $M=16$ and $128$, and two at $M=1$. With source propagation, these conversions disappear and each grouped program has the same executable instruction sections as its direct counterpart. Complete-call speedups of \SourceRangeGainMin{}--\SourceRangeGainMax{}$\times$ measure this realization at all three shapes. Execution checks cover overflowing and nonoverflowing groups, inactive members, tails, multiple consumers and 2/4/8-product groups. A narrow consumer keeps its declared value, while a widening consumer uses the exact wide representative.

\noindent\textbf{Preparation scope.} Preparation scope selects between two realizations of the same snapshot. Table~\ref{tab:construction-choice} fixes the source of the production Q4\_K program, Canonical program and parameters at $N=K=4096$, and compares the two legal realizations of Section~\ref{sec:compiler} with the default selection. Every time includes activation quantization, preparation and the complete projection. At $M=1$, the decoded-wide path avoids rearranging the snapshot into field planes; the default improves on encoded-field execution by \ConstructSGDecode{}$\times$ on SG2044 and \ConstructKOneDecode{}$\times$ on K1. At $M=128$, repeated consumption amortizes the field preparation; the default improves on decoded-wide execution by \ConstructSGPrefill{}$\times$ and \ConstructKOnePrefill{}$\times$. The source-defined reuse extent drives the choice in Equation~\eqref{eq:construction-choice}. For this encoding and these targets, the derived guard selects decoded execution through \ConstructSGThreshold{} and \ConstructKOneThreshold{} consumers, respectively.

\begin{table}[!t]\centering\small
\caption{Two legal realizations of the same Q4\_K program. Complete times are geometric means of two process medians in ms, with $N=K=4096$ and identical RVV register-group multiplier (LMUL=1) and unroll=1 parameters. Fields uses the encoded-field realization, arranging the snapshot into field planes; Wide dot uses the decoded-wide realization, keeping its records contiguous and decoding them at each use. Default selects between them with Equation~\eqref{eq:construction-choice}.}
\label{tab:construction-choice}
\setlength{\tabcolsep}{5pt}
\begin{tabular}{@{}lrrrrl@{}}\toprule
CPU & $M$ & Fields & Wide dot & Default & Choice\\\midrule
\ConstructionRowsEN
\bottomrule\end{tabular}
\end{table}

The author's program supplies every input to this selection. The field map determines the record bytes, groups and snapshot layouts used by the estimates, the snapshot's missing row axis supplies the consumer count $u$, and field types bound the four-product group, allowing an exact wide implementation of its declared \code{i16} result. Both realizations consume the original snapshot, apply each scale to its own group and keep updates and stores in source order.

Sharing guides where those integer fragments are formed. With the source and bindings fixed, constructing fragments at the shared producer reduces the single-row per-block Q4\_K projection from \SharedQFourBefore{} to \SharedQFourAfter{}\,ms and Q6\_K from \SharedQSixBefore{} to \SharedQSixAfter{}\,ms. Instructions per 128 calls fall from 238 to 65 million and from 366 to 68 million. The consumers reuse decoded fragments while the original read, partials and state updates remain unchanged.

\noindent\textbf{State lifetime.} State observations guide integer reduction. Table~\ref{tab:deferred-reduction} fixes the subgroup-traversal source and byte-identical Canonical program, and enables the deferred realization of Section~\ref{sec:compiler}. Carrying partial lanes across coefficient groups postpones horizontal reduction until the integer total is consumed, improving the three applicable configurations by \DeferredQFourMany{}--\DeferredQSixOne{}$\times$. The lowered Q6\_K 4/8 update does not take this form and retains its execution. In Figure~\ref{fig:source-organization}, subgroup traversal receives this realization at both single-row shapes and at Q6\_K $M=128$. Whole-block weighting at the latter shape remains \AuthorQSixDeferredBlock{}$\times$ faster because it additionally removes work per coefficient group outside the state recurrence.

\begin{table}[!t]\centering\small
\caption{Deferred integer reduction on x86 with unchanged source and Canonical IR. Times are geometric means of two process medians in ms, including quantization and complete projection. Row/column groups are fixed; $N=256,K=4096$.}
\label{tab:deferred-reduction}
\setlength{\tabcolsep}{7pt}
\begin{tabular}{@{}lrrrrr@{}}\toprule
Format & $M$ & Row/column group & Direct & Deferred & Speedup\\\midrule
\DeferredRows
\bottomrule\end{tabular}
\end{table}

Knowing who uses a value and until when lets the compiler keep the representation its next consumer needs. Array forwarding eliminates intermediate stores and reloads between a private producer and its consumer traversal, improving RMSNorm by \ForwardRMS{}$\times$ and LayerNorm by \ForwardLN{}$\times$. In the K1 matrix kernels, fragment retention keeps accumulators in matrix form across updates and converts them at the final consumer. For affine fields, which carry a zero point, prefill and decode improve by \FragmentAffine{}$\times$ and \FragmentAffineDecode{}$\times$; centered decode, which subtracts a fixed midpoint, improves by \FragmentCenteredDecode{}$\times$. Consumer-driven layouts arrange the fragment for its subsequent uses, improving affine prefill by \LayoutAffine{}$\times$. Explicit initialization and handoff identify the interval over which the fragment represents the same logical state.

Together, these studies show two distinct contributions to the complete results of Section~\ref{sec:eval-perf}. Author decisions change the work; for a fixed program, the compiler selects how that work is physically realized. The compiler recovers deferred reduction from coefficient-group updates, and a whole-block source still runs faster after that transformation. In the opposite direction, the preparation extent an author declares by staging a snapshot selects its physical realization, so the two realizations of Table~\ref{tab:construction-choice} each win where that extent favors them. The complete kernels perform as they do because source definitions give authors a direct way to reorganize work and give the compiler the facts it needs to execute the chosen organization efficiently.

\section{Discussion}
\label{sec:discussion}
\paragraph{Which decisions belong to the author.} Decisions that change numerical behavior or the amount of work belong in source, because their value changes with method, shape and target. Accumulating RMSNorm in FP32 is a numerical choice under a contract, whole-block weighting removes work that deferred reduction leaves in place, and retaining an output helps single-row projections while multirow tasks favor per-block updates. An author or autotuner selects them, leaving the other definitions in use. Whether a snapshot is realized as field planes or a narrow partial as a wide dot follows from facts the program states, and the compiler settles it for each target and shape.

\paragraph{Portability.} A method is written once: its Encoding, field helper and arithmetic serve every target, and a target adapts a program through parameter bindings or a numerical variant where it rewards one. A target is supported once: its representations and cost estimates live in the backend and serve every method. A format author works only on what the format means, such as Q6\_K's centered codes and coefficient groups, and the small increments of Section~\ref{sec:eval-model} come from the organization and realization the author no longer restates. When a format exposed a new relation, the compiler change stayed general: NVFP4 added materialization in original coordinates, IQ2\_XXS drove active-domain propagation and contiguous local planning, and MXFP4 needed no change.

\paragraph{Correctness.} The argument follows the same division. Theorem~\ref{lem:partition} establishes partitioning, the delivery of observed inputs and effect order once over Rules~\ref{rule:free-axis}--\ref{rule:effects}; each primitive adds a separate obligation to realize its declared operation on its operand domain, which Equation~\eqref{eq:exact-width} discharges for a wide dot. Differential execution exercises the implemented backends at the boundaries these premises name, and a further realization that follows the rules adds its primitive obligations under these rules.

\paragraph{Adoption.} Prepared activations, weights and state have real lifetimes in a production engine, which lets generated kernels enter it. Inside GGML, weights persist across calls, activation quantization serves one call's output tasks and each worker owns its output range. Generated computation binds to packed operands at GGML's x86 call sites and to IME call sites on SpacemiT processors, and the same computation runs under \weft{}'s standalone grid. Developers can adopt kernels one operator at a time.

\section{Related Work}
\label{sec:related}
Recent systems have brought numerical representation into compilation. Ladder expresses low-precision data types as tensor types and schedules their conversion across the memory hierarchy, QFactory retains quantization mappings and groups, and Tilus offers GPU kernels a tile-level virtual machine over arbitrary low-precision types with explicit layouts~\cite{ladder2024,qfactory2025,tilus2026}. Method-specific work shows what this structure is worth: lookup-based multiplication, low-bit matrix execution and customized attention exploit properties of their own methods~\cite{lutgemm2024,tmac2025,marlin2025,dong2025flexattention,ye2025flashinfer}, data-reuse and multi-level optimization cross operator and level boundaries~\cite{welder2023,wu2025mirage}, and generators use numerical knowledge to drive implementation~\cite{heinecke2016libxsmm,frigo2005fftw,puschel2005spiral}. \weft{} extends this direction to a common CPU programming layer, where a new method supplies its field interpretation, arithmetic form and state and reuses that knowledge in complete kernels.

Instruction construction also improves when numerical facts reach it. Bitwidth analysis propagates value bounds to determine required widths~\cite{stephenson2000bitwidth}; Rake synthesizes instruction selection for Halide programs, Pitchfork lowers fixed-point IR through rules predicated on value bounds, and Hydride derives instruction selectors from vendor ISA semantics~\cite{ahmad2022rake,root2024pitchfork,kothari2024hydride}. \weft{} connects this step to what the author wrote: a field map bounds an operand, a group fixes its numerical result, and a consumer determines which result must be delivered and retained. Index and effect information plays the matching role for data movement: Dex types array index sets and tracks effects in a functional array language~\cite{paszke2021dex}, and Rfactor makes a reduction's partial results a program object~\cite{suriana2017rfactor}. In \weft{}, axis identities relate stored field coordinates to free outputs and reduction terms, so physical partitioning follows the coordinates that preparation and state already use.

Representation and physical realization still have to meet. TACO's format abstraction builds storage from coordinate levels, and related systems compile ragged and sparse computation~\cite{kjolstad2017taco,chou2018formats,fegade2022cora,ahrens2025finch}. Execution mappings such as Linear Layouts and CuTe relate coordinates to execution and storage~\cite{layouts2026,nvidia2026cute}, while array languages, rewrite strategies and performance-portability layers retain program structure or separate programs from backends~\cite{henriksen2017futhark,steuwer2015rewrite,steuwer2017lift,hagedorn2020elevate,edwards2014kokkos}. \weft{} encodings describe fields within packed records, whose bits and coordinates stay visible to arithmetic consumers and preparation analysis. The author declares this map, and the compiler combines it with each consumer's free and reduction axes to construct the operand representation. Encoded fields, typed groups and level-owned snapshots and state thus enter one CPU kernel program, so a new method reuses both its source definitions and the compiler mechanisms that implement them.

\section{Conclusion}
\label{sec:conclusion}
CPU kernels are hard to write because their organization and its physical realization are written together. \weft{} separates them. A \weft{} program states field interpretation, arithmetic form, preparation scope and state lifetime at independent logical scopes, which fix what is observed and not where values reside. The compiler chooses storage, operand supply and instructions under that meaning, and a partition-preservation theorem establishes the permitted results and effects of splitting logical values and state across physical storage. Built by extending Triton, \weft{} generates vector and matrix code for x86 and RISC-V. Across \OverallMatched{} matched operator--platform comparisons, generated kernels reach per-target geometric-mean speedups of \OverallGMMin{}--\OverallGMMax{}$\times$ over production libraries, and inside llama.cpp they improve prefill and decode by geometric means of \OverallAppPrefillGM{}$\times$ and \OverallAppDecodeGM{}$\times$. A second weight format takes \VNFormatTokens{} source tokens, because a new method starts from the definitions and compiler mechanisms written for earlier ones.

Several directions follow. ARM's vector and matrix extensions offer fixed-width, scalable and matrix execution, the same kinds of resources the current backends target, and we plan a backend for them over Canonical Kernel IR. Adding a GPU backend at the same boundary would let a method's organization be written once for both CPUs and GPUs. Randomized compositions of levels, groups and effects under differential execution will test more of the combinations the semantics admits. Agents can search arithmetic forms, preparation scopes and state lifetimes: each candidate has defined numerical semantics, checked against a contract before measurement ranks it.

\bibliographystyle{ACM-Reference-Format}
\bibliography{references}
\appendix
\section{Core Semantics and Composition}
\label{app:semantics}
We expand Section~\ref{sec:model-semantics} for one core program $\mathcal P$ whose encodings, partitions and operation types are fixed by constexpr bindings $\kappa$ and \code{tl.auto} bindings $\beta$. Runtime shapes and View bindings supply the remaining extents and storage. Different bindings define different programs.

\subsection{Programs, Types and Coordinates}
The core syntax is
\begin{equation}
\begin{aligned}
s::={}&x=e\mid\operatorname{store}(r,e)\mid s;s\mid\operatorname{if}(e,s,s)\mid\operatorname{for}(i,e,e,s)\\
&\mid\operatorname{while}(e,s)\mid\operatorname{return}(\bar e)\mid\operatorname{level}(D,h,S,T,B),\\
e::={}&k\mid x\mid V[\bar e]\mid e.f\mid\operatorname{load}(r)\mid op(\bar e)\mid f(\bar e).
\end{aligned}
\label{eq:core-syntax}
\end{equation}
The level regions $S,T,B$ come from source declarations; its handoff $H$ selects the body's final carried values. Kernels return results through external stores, while helpers may return value tuples.

Types $\tau=\langle t,A,\sigma\rangle$ and active predicates follow Section~\ref{sec:model-semantics}. Scalars have no axes; type equality compares $t,A,\sigma$, independently of activity. The judgment $\Gamma;\Lambda\vdash s:\Gamma'\triangleright\epsilon$ records incoming and normal outgoing types and effects. Context $\Lambda$ supplies the current point, read-only staged names and helper return signature. Only normal paths require $\Gamma'$; every return path matches the helper signature.

Compatible axes give pointwise operand projections $\pi_i$:
\begin{equation}
\frac{\Gamma\vdash e_i:\tau_i\quad
      \operatorname{compatible}(\tau_1,\tau_2)\quad
      t=\operatorname{resultType}(op,t_1,t_2)}
 {\Gamma\vdash op(e_1,e_2):\langle t,A_1\cup A_2,\sigma\rangle}.
\label{eq:app-pointwise}
\end{equation}
The ordered union follows the operation's axis rule. At $c$, the payload is $op(v_1(\pi_1(c)),v_2(\pi_2(c)))$ and activity conjoins the required operand predicates. Broadcasting repeats a value along a permitted missing axis. Reductions remove their selected axes; contractions retain free axes and combine active terms through their operand projections. \code{select} evaluates both operands, then selects the payload and predicate under its condition predicate.

For the integer groups of Equation~\eqref{eq:model-group}, both operands share a final axis $g$ of declared extent $d$. Other axes broadcast by identity with matching shared extents. A positive bound integer $n$ gives the group size, and \code{into} selects result element type $t$:
\begin{equation}
\frac{\begin{gathered}
\Gamma\vdash a:\langle t_a,A_a\cdot g,\sigma_a\cdot d\rangle\qquad
\Gamma\vdash b:\langle t_b,A_b\cdot g,\sigma_b\cdot d\rangle\\
\sigma_a=\sigma_b\ \text{on }A_a\cap A_b\qquad
n>0\qquad d>0\qquad n\mid d
\end{gathered}}
{\Gamma\vdash\operatorname{mac\_groups}(a,b,n,\mathrm{into}{=}t):
 \langle t,A\cdot g,\sigma\cdot(d/n)\rangle}.
\label{eq:app-mac-groups}
\end{equation}
Here $t_a,t_b,t$ are integer types, $A=A_a\cdot(A_b\setminus A_a)$ preserves the left outer axes followed by right-only axes, and $\sigma$ retains their extents. Axis $g$ keeps its identity and indexes groups: $j$ combines input coordinates $[nj,n(j+1))$. The declared extent is $d/n$; active prefixes of lengths $\ell_a,\ell_b$ give $\lceil\min(\ell_a,\ell_b)/n\rceil$ active groups under Equation~\eqref{eq:model-group}, including a possibly partial last group.

Encoding $E$ maps field bits to a record of logical extent $r_E$:
\begin{equation}
\frac{\Gamma\vdash v:\langle E,A_o\cdot a_r,\sigma_o\cdot r_E\rangle
      \quad f\in\operatorname{fields}(E)}
 {\Gamma\vdash v.f:\operatorname{fieldType}(E,f,A_o,\sigma_o)}.
\label{eq:app-field}
\end{equation}
Decoding replaces the complete record axis with the field shape, retains outer coordinates and derives activity from the bits read. It assigns no numerical use to fields and excludes padding.

\subsection{Storage, Snapshots and Numerical Operations}
Storage $\mu$ maps addresses to bytes. A View specifies its base, encoding, axes, shape, strides, alias group and permissions. Region $r$ maps active coordinates to bits with footprint $F(r)$; writable coordinates must not overlap:
\begin{equation}
\begin{gathered}
\frac{\Gamma\vdash r:\operatorname{Region}(E,D)\quad\operatorname{readable}(r)}
 {\Gamma;\Lambda\vdash x=\operatorname{load}(r):
  \Gamma[x\mapsto\operatorname{Value}(E,D)]\triangleright R(F(r))},\\[4pt]
\frac{\Gamma\vdash r:\operatorname{Region}(t,D)\quad
      \Gamma\vdash v:\operatorname{Value}(t,D)\quad\operatorname{writable}(r)}
 {\Gamma;\Lambda\vdash\operatorname{store}(r,v):\Gamma\triangleright W(F(r))}.
\end{gathered}
\label{eq:app-load-store}
\end{equation}
Snapshots, stores and conversions obey Section~\ref{sec:model-semantics}. Logical footprints select bits; alias checks use byte spans, including read--modify--write containers in physical access ordering. The invocation checks disjoint spans between distinct alias groups, including a named group and the shared default group of unannotated arguments.

An event $e$ comprises its source location and dynamic level-instance, ordinary-loop and helper-call identities; $(e,c)$ identifies its coordinate $c$. Successive stores to one address remain distinct events. Unique delivery concerns these identities, not addresses.

Pairwise sums use the active-member rule of Equation~\eqref{eq:model-group} at their declared type; casts preserve coordinates. Floating-point permissions apply to closed reductions and dot products and eligible same-scope multiply--adds as defined in Section~\ref{sec:model-semantics}. Number extrema select the numeric operand for one NaN and NaN for two; propagating extrema select NaN for either. Both select $+0$ for mixed-zero maxima and $-0$ for minima. Tolerances do not define the allowed behavior set.

\subsection{Control, Initialization and Handoff}
Evaluation completes as $\kappa_s::=\operatorname{Normal}(\rho',\mu',\eta')\mid\operatorname{Return}(\bar v,\mu',\eta')$, where $\rho$ holds SSA values and $\eta$ the event trace:
\begin{equation}
\begin{gathered}
\frac{\langle s_1,\rho,\mu,\eta\rangle\Downarrow
          \operatorname{Normal}(\rho_1,\mu_1,\eta_1)\quad
       \langle s_2,\rho_1,\mu_1,\eta_1\rangle\Downarrow\kappa_s}
 {\langle s_1;s_2,\rho,\mu,\eta\rangle\Downarrow\kappa_s},\\[4pt]
\frac{\langle s_1,\rho,\mu,\eta\rangle\Downarrow
          \operatorname{Return}(\bar v,\mu_1,\eta_1)}
 {\langle s_1;s_2,\rho,\mu,\eta\rangle\Downarrow
          \operatorname{Return}(\bar v,\mu_1,\eta_1)}.
\end{gathered}
\label{eq:app-sequence}
\end{equation}
An \code{if} executes the branch selected by its scalar condition. Normal loop iterations preserve carry types; zero iterations return the entry carry. A return propagates through branches, loops and levels to its helper boundary, preserving the completed effect prefix. The caller receives only declared results; permitted empty fallthrough returns the empty tuple.

Helper substitution uses actual axis and extent identities, not coincidentally equal names or lengths; parameters sharing a logical dimension must be compatible. Inlining preserves return signatures and effects. Rule~\eqref{eq:level-rule} fixes level visibility: staged names are read-only, state has a typed or compatible scalar initializer, and body-local definitions remain local. The nearest same-axis ancestor supplies the active range even across intervening axes; a sliced region reports its active length.

Equation~\eqref{eq:state} extends to traces by threading $\eta$ through $S,T,B$ and appending a handoff checkpoint after $H$. The external capture stays fixed as memory advances. A return skips the remaining body, handoff and later instances. An empty domain ($q=0$) executes no initializer and returns its entry carry and memory. Observation erases internal checkpoints.

\subsection{Composition Closure}
\label{app:semantics-closure}
\begin{weftproposition}[Composition closure]\label{prop:closure}
Suppose each primitive's typing rule fixes its result type, coordinate relation and effect footprint. Every terminating execution of a well-typed statement completes normally with its declared outgoing environment or returns its helper's declared signature. Its effects are those of the executed primitives, with conflicts in source order.
\end{weftproposition}
\begin{proof}
Induct on statement structure and executed loop or level iterations.
\emph{Primitive:} the operation rule supplies its type, coordinates and effects; visibility restricts uses to available definitions.
\emph{Sequence:} Equation~\eqref{eq:app-sequence} passes a typed normal environment or propagates a return without executing the continuation.
\emph{Branch:} the selected path has the normal output or helper return signature.
\emph{Loop:} entry carry $C$ establishes the zero-iteration case; each normal body returns $C$, and an early return preserves its completed effect prefix.
\emph{Helper:} substitution preserves parameter types and logical identities; its boundary consumes the return and exposes only declared results and effects.
\emph{Level:} Rule~\eqref{eq:level-rule} types both initializers from the fixed capture and current point, excluding unavailable sibling or body definitions. Their results and carry $C$ supply the body. Normal handoff returns $C$ for the next instance; returns propagate. Empty domains keep entry values, and tails alter activity, not types. Each case tracks effects together with values, covering shared snapshots and coupled states.
\end{proof}

\subsection{Block-State Composition}
\noindent\textbf{Example (Welford).} A state tuple holds integer count $n$ and floating-point $\mu,M_2$. A block summary $(n_b,\mu_b,M_{2,b})$ merges by
\begin{equation}
\begin{aligned}
n'&=n+n_b,&\delta&=\mu_b-\mu,&r&=n_b/n',\\
\mu'&=\mu+\delta r,&M_2'&=M_2+M_{2,b}+\delta^2nr.
\end{aligned}
\label{eq:model-welford}
\end{equation}
The active count $n_b>0$ ensures $n'>0$; empty domains perform no merge. The helper uses the old tuple, including old $n$ in the final term, and returns all three new values together. This typed tuple supplies the carry of Rule~\eqref{eq:level-rule}.

\subsection{Representation Preservation}
\label{app:semantics-preservation}\label{app:deferred-reduction}
A map $\phi_v$ relates physical fragments to logical coordinates of $v$; slice $P$ represents $R_Pv$ with its active predicate. Read-only values may have several copies. Cross-slice inputs are assembled from their producer coordinates without changing visible storage. Stores have one delivery per active $(e,c)$, and handoff checkpoints preserve the correspondence for carries.

\begin{weftlemma}[Snapshot supply]\label{lem:prepared-value}
Each realization in Rule~\ref{rule:prepared} supplies the payload and activity of the source load observation.
\end{weftlemma}
\begin{proof}
A retained value $u_j$ survives writes to its original View. A pure expression recomputed from saved operands with the same numerical evaluations equals its original value by expression induction. For a reread, each intervening write is disjoint from the load footprint $F_j$, so induction over those writes preserves its selected bits. This check applies to each load separately, including multi-load initializers. A possibly interfering write instead requires retaining the observed value. The unchanged decoding map supplies the same coordinates.
\end{proof}

\begin{weftlemma}[Inactive-coordinate elimination]\label{lem:active-domain}
Under Rule~\ref{rule:active}, padding changes neither active results nor visible memory; an empty level keeps its entry carry and memory.
\end{weftlemma}
\begin{proof}
Restriction intersects activity with $P$. Padded coordinates cause no invalid access or trapping or undefined arithmetic and are excluded before combining operations. Reductions, contractions and groups therefore receive the same active terms and wrap positions. Integer additions may use zero; floating-point masking or identities must respect the declared signed-zero and extrema semantics. Stores keep their address maps and active coordinates, preserving unrelated fields and padding. Empty domains execute no initializer.
\end{proof}

\begin{weftlemma}[Free-axis restriction]\label{lem:free-axis}
For $F$ satisfying Rule~\ref{rule:free-axis} and fixed permitted primitive evaluations,
\begin{equation}
R_PF(s,u)=F_P(R_Ps,R_Pu).
\label{eq:restriction-commutes}
\end{equation}
Correspondingly restricted initial states and inputs give $s_i^t=R_{P_i}s^t$ after each slice's own $t$th completed update.
\end{weftlemma}
\begin{proof}
A pointwise projection retains coordinate $c_a$ or selects an operand lacking axis $a$, so restriction supplies the same operands. A selection on $a$ must keep $c_a$; a gather elsewhere requires explicit delivery. Reducing another axis retains all terms and the same permitted reduction tree. Groups retain members and wraps; contractions whose reduced axes exclude $a$ retain their terms; casts retain coordinates and numerical positions. Sequencing composes these equalities. Scalar control and nested bounds independent of the restricted payload, predicate and extent select the same branches and iterations, completing structural induction.

Lemma~\ref{lem:prepared-value} supplies initializer loads. Pure initial values restrict accordingly; an effectful initializer executes once and supplies its pieces under Rule~\ref{rule:effects}. Induction on successive updates establishes the state relation independently for each slice. Axis identities and data and control dependencies, not equal extents, determine applicability.
\end{proof}

\begin{weftlemma}[Exact widening]\label{lem:exact-width}
For disjoint signed $w$-bit groups whose active mathematical sums lie in $[-2^{w-1},2^{w-1})$, Equation~\eqref{eq:exact-width} holds for $W\ge w$.
\end{weftlemma}
\begin{proof}
Wrapping is the identity on each sum, and sign extension preserves it. Addition modulo $2^W$ combines these values independently of grouping; inactive terms contribute nothing. Other consumers still receive their declared narrow values.
\end{proof}

\begin{weftlemma}[Deferred integer reduction]\label{lem:deferred-reduction}
Let $z_{j,g}$ be an update term after its declared narrow wrap and widening, $c_j$ its integer coefficient, and $\biguplus_lP_{j,l}=G_j$. With $W$ the state width and all arithmetic modulo $2^W$, define
\begin{equation}
\begin{aligned}
s_{j+1}&=s_j+c_j\!\sum_{g\in G_j}\!z_{j,g},&
a_{j+1,l}&=a_{j,l}+c_j\!\sum_{g\in P_{j,l}}\!z_{j,g},\\
a_{0,l}&=[l=0]s_0,&s_{\mathrm{out}}&=\sum_l a_{\mathrm{out},l}.
\end{aligned}
\label{eq:deferred-state}
\end{equation}
If the state feeds only its update and next iteration until exit, then $\sum_la_{j,l}=s_j$ after every update and the exit sum gives the source result.
\end{weftlemma}
\begin{proof}
Distributivity and induction on $j$ give the equality. Exactly one lane receives $s_0$, covering zero iterations; inactive terms contribute zero. No observer requires an earlier lane sum. Narrow wraps stay inside $z_{j,g}$; floating-point updates and no-wrap operations do not use this rule. The lane sum is the state's representation map.
\end{proof}

\noindent\emph{Observation.} Let $\chi$ be a terminating execution of $\mathcal P$ or $\mathcal L(\mathcal C_\beta)$ from the entry $\iota$ of Theorem~\ref{lem:partition}. $\operatorname{Proj}(\chi)$ records delivered coordinate values and source accesses with their event identities, erasing private transfers after recording their delivered values. For a source execution, the representation is the identity: each value supplies its own coordinates and each access its own event. Multiple physical steps may implement one event; an exact fusion supplies its unobserved intermediate values by its proved equivalence. Packed read--modify--write projects to one active-bit update without an intervening container access. Define
\begin{equation}
\operatorname{Obs}(\chi)=
 \bigl(\mu_{\mathrm{ext}},\bar v_{\mathrm{return}},
       [\operatorname{writes}(\operatorname{Proj}(\chi))]_{\sim}\bigr),
\label{eq:app-observation}
\end{equation}
where $\mu_{\mathrm{ext}}$ is final visible memory, $\bar v_{\mathrm{return}}$ the returned tuple (empty for a kernel), and writes are assembled by $(e,c)$. Internal checkpoints are erased. The class $[\operatorname{writes}(\operatorname{Proj}(\chi))]_{\sim}$ contains the write sequences obtained by exchanging adjacent independent events in the full projected trace; reads and dependencies therefore still constrain write order. At the same entry $\iota$, define
\begin{equation}
\operatorname{Beh}(\mathcal P)=\left\{\operatorname{Obs}(\chi_s)\ \middle|\;
\begin{gathered}
\chi_s\text{ is a permitted terminating}\\
\text{source execution of }\mathcal P\text{ from }\iota
\end{gathered}\right\}.
\label{eq:app-behavior}
\end{equation}
A permitted execution makes one floating-point choice allowed by Section~\ref{sec:model-semantics} for each dynamic operation and result coordinate, and delivers it to every consumer.

\begin{weftlemma}[Independent events]\label{lem:independent-events}
With permitted numerical evaluations fixed, adjacent logical fragment events having no data or control dependence or conflicting access footprint, including packed containers, commute without changing recorded values or visible memory.
\end{weftlemma}
\begin{proof}
Neither event supplies an operand or control decision to the other. Neither reads bits the other writes, and their writes have disjoint access containers. Each therefore records the same values and memory updates in either order.
\end{proof}

\begin{proof}[Proof of Theorem~\ref{lem:partition}]
\emph{Projection.} Fix a terminating execution $\chi$ of $\mathcal L(\mathcal C_\beta)$ from $\iota$. Project it and form the graph of operand, control and conflicting-effect dependencies. Rule~\ref{rule:effects} preserves its edges; Rule~\ref{rule:prepared} preserves moved-read values. Pure recomputation adds no source observation. This projection concerns delivered values, not rearrangement of machine instructions or continued allocation of private registers.

\emph{Normalization.} Incomparable events commute by Lemma~\ref{lem:independent-events}, with delivered floating-point choices fixed. Successive exchanges normalize the finite trace to source-event order, collecting an operation's coordinates after its producers. Disjoint slice events can commute even if one slice finishes before another starts.

\emph{Simulation.} At each completed source event, maintain corresponding fragment values $R_Pv$, activity and visible memory. The common entry $\iota$ and representation $\phi$ establish the relation. Lemmas~\ref{lem:prepared-value} and~\ref{lem:free-axis} preserve input observations and pure computations, including snapshots across alias writes; the primitive premise supplies declared operations or proved-equivalent replacements. Cross-slice assembly supplies required coordinates, and Lemma~\ref{lem:active-domain} excludes additional observations. Unique $(e,c)$ delivery updates exactly the source's active addresses. Conflicting writes retain order, and packed read--modify--writes remain indivisible. Effectful shared events and initializers execute once; repeated pure decisions agree. Each state satisfies Equation~\eqref{eq:state-slicing} at its own update index; Lemma~\ref{lem:deferred-reduction} supplies the alternative lane representation.

\emph{Floating-point choice.} For each dynamic operation and result coordinate, choose the permitted source evaluation producing the delivered value. Copies and recomputations share that evaluation, so every consumer agrees and subsequent control follows the same path. Permitted FMA uses the corresponding fused source evaluation.

\emph{Completion.} Handoff assembles completed dependencies into the carry signature. Early return waits for preceding slice effects before delivering its values and completed prefix to the helper. Induction over executed instances, including empty domains and active tails, yields a permitted terminating source execution $\chi_s$ from $\iota$. Integer results agree exactly and floating-point evaluations make permitted choices. The executions have the same final memory, returned values and write class, so $\operatorname{Obs}(\chi)=\operatorname{Obs}(\chi_s)\in\operatorname{Beh}(\mathcal P)$.
\end{proof}
The result composes over a grid when write containers are disjoint and no instance reads a container another writes during the call. Its synchronous boundary makes completed outputs available to the next call.

\subsection{Connection to the Implementation}
\label{app:semantics-implementation}
Table~\ref{tab:implementation-premises} connects the premises to structural checks, analyses, target construction and existing validation. Primitive implementations supply the declared arithmetic and transfers; Appendix~\ref{app:validation} gives the test categories and counts.
\begin{table}[!t]\centering\small
\caption{Construction premises, implementation interfaces and related validation from Appendix~\ref{app:validation}.}
\label{tab:implementation-premises}
\setlength{\tabcolsep}{4pt}
\begin{tabularx}{\linewidth}{@{}>{\raggedright\arraybackslash}p{.22\linewidth}>{\raggedright\arraybackslash}X>{\raggedright\arraybackslash}p{.24\linewidth}@{}}
\toprule Premise & Checking or construction interface & Test coverage\\\midrule
Level typing, Eq.~\eqref{eq:level-rule} & Kernel verifier: domains, initializers, carries and results. MLIR dominance: visibility. & Initialization, visibility, coupled state\\
Rule~\ref{rule:free-axis}: free axes & Logical-axis analysis and target projection preserve operand coordinates and enclosing control. & Reference partitions\\
Rule~\ref{rule:prepared}: observed inputs & Storage-lifetime analysis checks writes. RISC-V materializes and verifies snapshots; x86 projects saved values and checks moved reads. & Snapshots across alias writes\\
Rule~\ref{rule:active}: activity & Validity propagation and masked transfers. & Empty domains and tails\\
Rule~\ref{rule:effects}: effects & Target construction orders dependencies and conflicting accesses. & Helper returns and alias writes\\
Groups and widening, Eqs.~\eqref{eq:app-mac-groups},~\eqref{eq:exact-width} & Grouped-operation verification and shared integer-range analysis at consumers. & Overflowing and exact groups; multiple consumers\\
Floating point & x86 closed-reduction marker and identity initializer. FMA checks scope, precision and single use; RISC-V also checks intervening regions and writes. & Attention and Welford full outputs\\
\bottomrule
\end{tabularx}
\end{table}

\section{Measurement and Implementation Details}
\label{app:measurement}
\subsection{Workloads and Validation}
\label{app:validation}
Operator threads are pinned to logical CPU 48 (SG2044), 3 (K1), 8 (K3) and 32 (x86); the x86 thread study uses cores 32--39 and non-uniform memory access (NUMA) node 0. After three warmup calls and at least 50\,ms of warmup, each run alternates implementations for 21 batches of at least 20\,ms. Controlled studies use two independent processes; process latency is the median batch-mean time.

The 553 operator--platform cases include \OverallMatched{} matched timing comparisons (Table~\ref{tab:family-results}) and ten further numerical checks: causal attention on four targets, two x86 half-precision projections and four x86 implementations using the IME-format interface. Section~\ref{sec:eval-setup} specifies shapes and the general numerical contract; Table~\ref{tab:validation-contracts} supplements it.

\begin{table}[!t]\centering\small
\caption{Complete matched comparisons by family. Faster counts ratios above one; each comparison contributes once to its row's geometric mean.}
\label{tab:family-results}
\begin{tabular}{@{}lrrr@{}}\toprule Family & Comparisons & Faster & Geomean\\\midrule
\VNFamilyRowsEN
\bottomrule\end{tabular}\end{table}

\begin{table}[!t]\centering\small
\caption{Additional numerical checks. Tolerance pairs give absolute and relative limits.}
\label{tab:validation-contracts}
\setlength{\tabcolsep}{4pt}
\begin{tabularx}{\linewidth}{@{}>{\raggedright\arraybackslash}p{.24\linewidth}>{\raggedright\arraybackslash}X@{}}
\toprule Computation & Check scope and reference\\\midrule
Activation preparation & Independent byte check before output comparison; reference routine's rounding and scaling.\\
BF16, integer products & Large: 64 evenly spaced outputs and full-result finiteness. Small and medium: all outputs around tile boundaries, K tails and integer extremes; aligned cases confirm AMX execution. Checked integers match exactly.\\
Online attention & Every output against double precision; $(2\times10^{-5},2\times10^{-4})$.\\
Welford & Count exact; all mean and $M_2$ outputs against long double, $(10^{-5},10^{-4})$.\\
Application logits & Full vocabulary at last prefill and two teacher-forced decode positions; $(10^{-3},10^{-3})$.\\
\bottomrule\end{tabularx}\end{table}

Differential execution compares the core reference with the x86-64-v3 and x86-64-v4 profiles and SG2044: both target families run 30 semantic scenarios and 24 helper compositions; SG2044 adds eight cases for composed windows and constexpr-selected initialization. Four ill-formed combinations test front-end rejection. Reference partitions of 1, 4, 8 and 16 elements exercise coordinate slicing. Coverage includes initialization, visibility, coupled state, helper returns, empty domains, tails and snapshots across alias writes. Integer checks are exact, including overflow. x86 runtime tests cover empty and three-dimensional grids, worker checks before writes, repeated and concurrent calls, resource release and reconstruction after a fork. The 136 SG2044 and K1 construction cases cover activity, alias writes after staging, overflowing and nonoverflowing groups and multiple narrow-result consumers; paired projections check every output.

\subsection{Application Sampling and Compute Replacement}
Both x86 phases and K1 Llama~2 prefill use two independent processes; other RISC-V phases use one. Table~\ref{tab:application-roles} separates computation and preparation in the same eight-worker deployments. Replaced Llama~2 decode shapes include $(N,K)=(4096,4096),(4096,11008),(11008,4096)$; DeepSeek and Qwen include grouped-query projections and large output heads. Diagnostic intervals are clipped to the stage and merged across workers before computing coverage, excluding Llama~2's native Q6\_K head. Role timings use uninstrumented complete stages.

\begin{table}[!t]\centering\small
\caption{Whole-stage speedups from replacing computation, activation quantization, or both. Each value aggregates two independent processes with five windows per implementation.}
\label{tab:application-roles}
\begin{tabular}{@{}llrrr@{}}\toprule Model & Stage & Compute & Quantize & Both\\\midrule
\VEighteenAppRoleRows
\bottomrule\end{tabular}\end{table}

\begin{figure}[!t]\centering
\begin{subfigure}[t]{.49\linewidth}\includegraphics[width=\linewidth]{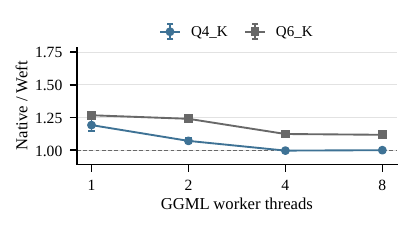}\caption{Decode, $M=1$.}\end{subfigure}\hfill
\begin{subfigure}[t]{.49\linewidth}\includegraphics[width=\linewidth]{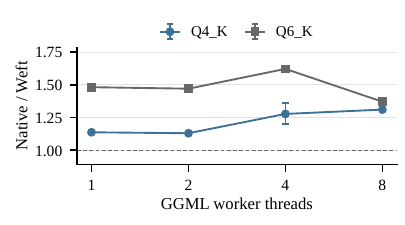}\caption{Prefill, $M=128$.}\end{subfigure}
\caption{Matrix-computation replacement within GGML on Xeon 8470Q, $N=256$, $K=4096$. Both implementations use the same Weft activation quantizer, graph and worker count. Native/Weft ratios include the common preparation and graph execution. Points are geometric means of paired process ratios; whiskers show their range.}
\label{fig:ggml-integration}\Description{Q4 and Q6 computation replacements within the same GGML execution at one, two, four and eight workers.}\end{figure}

\subsection{Software Prefetch Selection}
\label{app:prefetch}
After layout construction, x86 considers counted loops without nested regions or AMX operations. Loads must be read-only, full-mask, fixed-width vectors of at least 32 bytes, with addresses pure in the induction variable, totaling 512 bytes--32\,KiB per iteration. Cache-line hints plus distinct address operations must total at most 128. Complete streams within 32\,KiB use hardware streaming. Otherwise, $b$ bytes per iteration gives lookahead $\min(4,\lfloor32\,\mathrm{KiB}/b\rfloor)$. Hints require sufficient remaining iterations and either an inner stream exceeding four lookahead windows or an enclosing traversal exceeding a 1\,MiB budget. The budget is divided through loop levels without multiplying dynamic trip counts.

\subsection{Source Modification Details}
\label{app:source-edits}
Table~\ref{tab:format-addition} compares executable Q4\_K-only and Q4\_K+Q6\_K programs, checking each supported format. Counts expand embedded code and include factories, instances, entries, format parameters, helpers, schedules and instruction bindings. Formatting and docstrings are excluded. Identifiers, numbers and multicharacter operators count once; per-file edit alignments are summed.

Fixed libraries supply Weft's Q4\_K, Q6\_K and Q8\_K Encodings and Q8\_K quantizer; other approaches use GGML Q8\_K quantization through a host adapter. Triton CPU's tensor-preparation helper is counted. Common host invocation, allocation, loading, checking and timing are outside author code.

Like \code{calculate}, C, Exo and TensorIR weight partials before block reduction; Triton CPU weights reduced coefficient groups. Exo uses byte-VNNI bindings; TensorIR uses LLVM VNNI intrinsics, producer placement, splitting, vectorization and unrolling. Q4 uses unsigned-by-signed products; Q6 corrects signed inputs. C, Exo and TensorIR choose widths $\{128,256,512\}$ and row/column blocks $\{1,4\}\times\{1,4,8\}$; Weft varies those source groups, Triton CPU output blocks. At $M=1$, all test both state lifetimes, with groups $\{1,4,8\}$ for Weft and Triton CPU; multirow tasks update per block. Minimum geometric-mean time across the four combinations selects one binding before timing (Table~\ref{tab:route-bindings}). Weft and Triton CPU compile instruction widths.

\begin{table}[!t]\centering\small
\caption{Final bindings. For C, Exo and TensorIR, entries give instruction width in bits, followed by a slash and the row$\times$column block; Weft uses source groups; Triton CPU uses output block sizes. $R$ retains outputs across input blocks; other entries update per block.}
\label{tab:route-bindings}
\setlength{\tabcolsep}{3pt}
\begin{tabular}{@{}lrlllll@{}}\toprule Format & $M$ & Intrinsic C & Exo 2 & TensorIR & Triton CPU & Weft\\\midrule
\VNBindingRows
\bottomrule\end{tabular}\end{table}

\subsection{Implementation and Development Feedback}
\label{app:implementation}\label{app:language-binding}
Before target compilation, the front end resolves constexpr branches and binds \code{tl.auto} symbols or finite positive-integer candidates, saving bindings with the kernel. Row and column levels use \code{group}, block levels \code{extent}; a contraction's \code{engine} can constrain its execution class.

Native entries run in a persistent grid executor adapted from GGML~\cite{ggml2026llamacpp} or in existing application workers' partitions. x86 retains fragments within multi-output or state-updating iterations, avoids producer splitting that repeats decoding, and applies deferred reduction after dot selection unless partial states exceed half the vector register file. RISC-V compares transfer and storage costs of retained snapshots and sliced rereads.

Integer projection selects pure fixed-length operations with smaller consumer demands, shares identical demands and checks register and decoding cost before splitting. Consumer-layout selection derives candidates from matrix-unpack operations, checks coordinates and resource cost, and chooses the input or a candidate layout; six of the 48 paired artifacts change.

Implementation SLOC comprises front end \FrontendSLOC{}, Canonical IR and analyses \CanonicalSLOC{}, runtime and backend integration \RuntimeSLOC{}, x86 \XEightSixSLOC{}, RISC-V \RISCVSLOC{}, and application and format integration \IntegrationSLOC{}. Edits to \UpstreamFiles{} Triton~3.8 files add \UpstreamAdded{} and remove \UpstreamRemoved{} lines; other modules are new. The executor's \RuntimeExecutorSLOC{} lines comprise \RuntimeGGMLAdaptedSLOC{} adapted GGML lines and \RuntimeWeftAdapterSLOC{} for Weft interfaces, worker checks, affinity and lifetime management, retaining the MIT notice and source revision.

\begin{table}[!t]\centering\small
\caption{Development feedback on x86. Cold first call includes compiler API time; fixture and module preparation is separate. Cache and warm calls include Python grid launch.}
\label{tab:feedback}
\begin{tabular}{@{}lrrrr@{}}\toprule
Program & Compile (s) & First call (s) & Cache (ms) & Warm ($\mu$s)\\\midrule
\DevelopmentFeedbackRows
\bottomrule\end{tabular}\end{table}

Welford searches \TuningCandidates{} bindings in \TuningSeconds{} seconds including compilation (Table~\ref{tab:feedback}), resetting writes on isolated alias-preserving copies and saving the fastest. All candidates $(\mathrm{ROWS},\mathrm{BLOCK})=(1,64),(1,256),(4,256)$ pass full-output checks on empty, single-element, tail and complete domains. Replaying $(1,256)$ reproduces its output bit for bit.

\end{document}